\documentclass{aa}

\usepackage{graphicx}
\usepackage{txfonts}
\usepackage{amsmath,amssymb,bm}
\usepackage{natbib}
\usepackage[dvipsnames]{xcolor}
\usepackage[colorlinks=true]{hyperref}
\makeatletter
\renewcommand*{\aa@pageof}{, page \thepage{} of \pageref*{LastPage}}
\makeatother
\usepackage{cleveref}
\crefname{figure}{Fig.}{Figs.}\Crefname{figure}{Figure}{Figures}
\crefname{table}{Table}{Tables}\Crefname{table}{Table}{Tables}
\crefname{equation}{Eq.}{Eqs.}\Crefname{equation}{Equation}{Equations}
\crefname{section}{Sect.}{Sects.}\Crefname{section}{Section}{Sections}
\crefname{subsection}{Sect.}{Sects.}\Crefname{subsection}{Section}{Sections}
\crefname{subsubsection}{Sect.}{Sects.}\Crefname{subsubsection}{Section}{Sections}
\crefname{appendix}{Appendix}{Appendices}\Crefname{appendix}{Appendix}{Appendices}

\hypersetup{
    citecolor=RoyalBlue,
    linkcolor=blue,
    urlcolor=RoyalBlue
}
\usepackage[normalem]{ulem}
\makeatletter\AtBeginDocument{\g@addto@macro\@enddocumenthook{\NAT@swatrue\let\bibcite\NAT@testdef}}\makeatother
\definecolor{mypurple}{RGB}{135,10,190}
\definecolor{mygreen}{RGB}{0,130,0} 
\definecolor{softgreen}{RGB}{52, 168, 83}
\definecolor{emerald}{RGB}{80,200,120}
\definecolor{forestgreen}{RGB}{34,139,34}
\definecolor{mediumseagreen}{RGB}{60,179,113}
\definecolor{darkgreen}{RGB}{0, 128, 0}

\newcommand{\beq}{\begin{equation}}
\newcommand{\eeq}{\end{equation}}
\newcommand{\be}{\begin{equation}}
\newcommand{\ee}{\end{equation}}
\newcommand{\bea}{\begin{eqnarray}}
\newcommand{\eea}{\end{eqnarray}}

\usepackage{etoolbox,needspace}
\makeatletter\AtBeginDocument{\ifdefined\HyOrg@appendix\patchcmd{\HyOrg@appendix}{\clearpage}{}{}{\PackageWarning{paper}{appendix patch failed}}\else\patchcmd{\appendix}{\clearpage}{}{}{\PackageWarning{paper}{appendix patch failed}}\fi}\makeatother
\graphicspath{{./}}

\renewcommand{\dblfloatpagefraction}{0.75}
\begin{document}
\title{{Ultra-high-$z$ JWST galaxy candidates: \\ Redshift prior and likelihood choices in photometric selection}}

\titlerunning{Redshift prior and likelihood in ultra-high-$z$ selection}
\authorrunning{Haridasu, Gandolfi \& Lapi}
\author{
Sandeep Haridasu\inst{1,2,3}\fnmsep\thanks{sharidas@sissa.it} \and 
Giovanni Gandolfi \inst{5}\fnmsep\thanks{giovanni.gandolfi@inaf.it} \and
Andrea Lapi\inst{1,2,3,4}\fnmsep\thanks{lapi@sissa.it}
}

\institute{SISSA-International School for Advanced Studies, Via Bonomea 265, I-34136 Trieste, Italy
\and IFPU-Institute for fundamental physics of the Universe, Via Beirut 2, 34014 Trieste, Italy
\and INFN-Sezione di Trieste, via Valerio 2, 34127 Trieste, Italy
\and INAF-IRA, Via Gobetti 101, 40129 Bologna, Italy 
\and INAF--Osservatorio Astronomico di Roma, Via Frascati 33, I-00078 Monte Porzio Catone, Italy}

\date{Received XXX, accepted YYY}

\abstract
{The most extreme JWST galaxy candidates, at photometric redshifts $z\gtrsim15$, {are often selected from} multimodal redshift posteriors in which a Lyman-break solution competes with lower-redshift alternatives. The usual selection combines the integrated probability {above a certain redshift} $P(z>z_{\rm th})$, which depends on the redshift prior, with the $\chi^2$ difference between the best high- and low-redshift solutions{, which does not depend on it}.}
{ We quantify how the redshift prior and the treatment of faint fluxes affect the probability of a high-redshift solution, and we propose a diagnostic of the prior dependence that needs no astrophysical population prior.}
{ We compare priors uniform in redshift $z$ and in the scale factor $a=1/(1+z)$, which needs no arbitrary upper redshift cut. We analyse eleven published photometric candidates at $z\simeq15$--$32$ and ten spectroscopic controls, with template fits in EAZY and with physical SED fits in GalaPy, for which we compute the evidences of the high- and low-redshift regions. In EAZY analyses we also compare three treatments of the faint fluxes ($|S/N|<2$) that separate a Lyman-break solution from its low-redshift alternatives, with these fluxes used as measured, set to zero or omitted.}
{ The change of prior multiplies the posterior odds by $k\simeq[(1+z_{\rm low})/(1+z_{\rm high})]^2\simeq0.01$--$0.18$. For the family $\pi_n(z)\propto(1+z)^{-n}$ with $0\le n\le2$, the high-redshift probability decreases monotonically, and {the probabilities under the two priors, $P_a$ and $P_z$, therefore bound it from below and above for a given likelihood.} With measured fluxes, two of eleven candidates in EAZY and one of ten in GalaPy have $P_a\ge0.5$. The bright confirmed galaxies are robust under every choice. {Setting faint fluxes to zero in the likelihood brings the F200W-dropouts close to their published probabilities and raises the number of robust candidates in EAZY from two to five}, and the number of robust high-redshift classifications among the six known spectroscopic interlopers from three to four, whereas $k$ stays within 0.01--0.14 under every treatment.}
{ We recommend reporting $[P_a,P_z]$, the competing redshift solution, and how faint fluxes enter the likelihood for every new photometric candidate, as a guide for spectroscopic follow-up. A robust classification is still conditional on the adopted SED and noise models, as illustrated by CEERS-93316, a robust false positive in both EAZY and GalaPy analyses.}


\maketitle

\section{Introduction}
\label{sec:intro}

JWST has opened a new observational window on the first few hundred Myr of cosmic history \citep{castellano2022glass,naidu2022luminous,finkelstein2023ceers,robertson2023jades,carniani2024z14}. Deep NIRCam imaging has revealed galaxy candidates at $z\gtrsim10$, and recent searches have pushed photometric selections to $z\simeq15$--$30$ \citep{castellano2025extreme,gandolfi2025dropouts,gandolfi2025capotauro}. How many such galaxies exist is a key test of early galaxy formation, since a large number of bright galaxies at these epochs would require the first haloes to turn their gas into stars more efficiently than simple models predict \citep{boylankolchin2023stress,Yung2024}. For most of the extreme candidates, however, the redshift is so far only photometric, so their interpretation rests on the photometry, on the spectral energy distribution (SED) models and on the priors used in the fit. 

Spectroscopic follow-up has established that the unexpectedly abundant population is not solely a photometric artefact. In JADES, 42 candidates with spectroscopic redshifts {show only} a small mean photometric-redshift offset \citep{hainline2024jades}, while a compilation of 60 galaxies at $z_{\rm spec}=6.538$--$14.32$ supports a high bright-end number density relative to several theoretical models \citep{harikane2025uvlf}. The same follow-up programmes nevertheless identify low-redshift interlopers among the brightest candidates. In CAPERS the highest secure spectroscopic redshift is $z_{\rm spec}=12.98$, and several of the low-redshift interlopers show a Balmer break \citep{donnan2026capers}. Therefore, any conclusion on the number of early galaxies depends both on how many candidates are genuine and on how contaminated and complete the photometric samples are.

Photometric redshifts of these objects are delicate as their posteriors usually have more than one peak {\citep[see, e.g., the discussion in][]{gandolfi2025dropouts}}. The dropout that we attribute to the Lyman break at very high redshift can often also be produced at much lower redshift by a Balmer break, by strong nebular lines or by heavy dust attenuation, and CEERS-93316, a candidate at $z_{\rm phot}\simeq16$ that spectroscopy placed at $z=4.9$, shows how similar these alternatives can be \citep{arrabalharo2023confirm}. {Consequently, selections of ultra-high-$z$ candidates rely} on the integrated posterior mass above a threshold, $P(z>z_{\rm th})$, often combined with a minimum $\chi^2$ difference between the best high- and low-redshift solutions \citep{castellano2025extreme,gandolfi2025dropouts}. {Magnitude-dependent priors, which are calibrated on lower-redshift galaxies \citep{benitez2000bpz,brammer2008eazy}, are usually turned off at these redshifts}, and the posterior is then in practice computed with a prior flat in redshift.

In this work we point out that a prior flat in redshift is in itself a strong and consequential choice for these objects. {Redshift does not measure cosmic time uniformly, and a prior uniform in $z$ gives the interval $15<z<30$ the same weight as $0<z<15$,} although the former spans only $\sim0.2$\,Gyr of cosmic time. Moreover, since redshift is unbounded, the prior odds of the high-redshift region depend on the arbitrary upper bound of the redshift grid. The scale factor $a=1/(1+z)$ instead overcomes this, as it is bounded, $0<a\le1$, {and a prior flat in $a$ can be normalised without any assumed upper redshift cut.} We therefore compare the two priors to assess how much of the high-redshift probability of a candidate comes from the photometry and how much from the redshift range that the prior favours. We do not introduce any astrophysical population prior, such as a luminosity function, as we aim for a {diagnostic} that is as independent as possible of galaxy-formation models.

{Independent of the prior, a second factor enters the likelihood itself, namely how we treat the faint, low-significance fluxes ($|S/N|<2$) of a candidate}. We test three ways of using these faint measurements, which lie in the bands where a Lyman break and its low-redshift alternatives can predict different fluxes. We therefore also compare these treatments, to assess how much the photometric probabilities depend on how the data are treated in the fit, independently of any astrophysical prior, and not to judge any particular choice.

We apply this diagnostic to eleven published candidates at $z_{\rm phot}\simeq15$--$32$ with two independent SED-fitting branches, a template fit with EAZY \citep{brammer2008eazy} and a physical SED model with GalaPy \citep{ronconi2024galapy}, sampled directly in $z$ or in $a$ with the nested sampler nautilus \citep{lange2023nautilus}. We also apply it to ten controls with spectroscopic redshifts, four galaxies at $z>12$ and six low-redshift interlopers, which we compare with the photometric results. \Cref{sec:data} describes the sample, \cref{sec:methods} the two fitting branches and their likelihoods, and \cref{sec:measure} the change of prior, its consequences for the prior and posterior odds and the classification. \Cref{sec:results} presents the results, \cref{sec:discussion} discusses them, and \cref{sec:conclusions} summarises our conclusions.

\section{Sample}
\label{sec:data}

We analyse eleven published candidates at $z_{\rm phot}\simeq15$--$32$. Five are bright $z\simeq15$--$30$ candidates selected by \citet{castellano2025extreme} in the ASTRODEEP-JWST catalogues \citep{merlin2024astrodeep} of the CEERS, JADES and PRIMER fields (CEERS\_17384, JADES-GN\_9538, COSMOS\_107923, COSMOS\_84213 and COSMOS\_118438). For these five objects we take the corresponding photometric data from the public CDS/VizieR ASTRODEEP-JWST release.\footnote{\href{https://vizier.idia.ac.za/viz-bin/VizieR?-source=J\%2FA\%2BA\%2F691\%2FA240}{CDS/VizieR catalogue J/A+A/691/A240}.} Five are faint F200W-dropouts in CEERS, namely VICIADGO, LIZZAN, ARCERIO, NASPE and BUDIARA, presented in Appendix~C of \citet{gandolfi2025dropouts}, and the last one is Capotauro, a F356W-dropout in CEERS detected only in F410M and F444W \citep{gandolfi2025capotauro}, for which we use the photometry as presented in their Table~A.1.\footnote{The photometry is available in \href{https://arxiv.org/html/2502.02637v2\#A3}{Appendix~C for the F200W-dropout sample} and \href{https://arxiv.org/pdf/2509.01664v2\#page=14}{Table~A.1 for Capotauro}.} {As originally suggested by \citet{gandolfi2025capotauro}, and supported by the analysis of \citet{liu2026capotauro}, Capotauro might be an ultra-cool Galactic brown dwarf. To test the performance of SED-fitting codes on this class of objects, we retain it as a potential ultra-high-$z$ galaxy candidate.} Neither fitting branch includes stellar templates for this alternative. For each object we use the published HST and NIRCam fluxes and uncertainties in 8 to 16 bands between F435W and F444W, and retain low-significance fluxes, including negative values. {We do not use the MIRI fluxes of Capotauro, so that every object is fitted with HST and NIRCam bands only, nor its low-S/N NIRSpec spectrum, which yields no redshift.} In this way EAZY and GalaPy fit exactly the same measurements with the same filter curves (\cref{sec:methods}).

As control candidates we analyse ten objects with spectroscopic redshifts, namely MoM-z14 at $z=14.44$ \citep{naidu2025mom}, JADES-GS-z14-0 at $z=14.1793$ \citep{carniani2024z14,schouws2025z14}, JADES-GS-z13-1-LA at a systemic $z=13.01$ \citep{witstok2025lya}, GHZ2/GLASS-z12 at $z=12.342$ \citep{castellano2024ghz2}, and the interloper CEERS-93316, a former $z_{\rm phot}\simeq16$ candidate at $z=4.912$ \citep{arrabalharo2023confirm}. We use their published HST and NIRCam photometry \citep{naidu2025mom,helton2025miri,witstok2025lya,naidu2022luminous,zavala2023dusty} in the bands covered by our filter set, {without correcting the lensed objects for magnification,} and we fit them exactly as the main sample.\footnote{The photometry tables are available from the papers for \href{https://arxiv.org/abs/2505.11263}{MoM-z14}, \href{https://doi.org/10.1038/s41550-025-02503-z}{JADES-GS-z14-0}, \href{https://doi.org/10.1038/s41586-025-08779-5}{JADES-GS-z13-1-LA}, \href{https://doi.org/10.3847/2041-8213/ac9b22}{GHZ2/GLASS-z12}, and \href{https://arxiv.org/abs/2208.01816}{CEERS-93316}.} We add the five F200W-dropouts of \citet{castellano2025extreme} that CAPERS spectroscopy \citep{donnan2026capers} has placed at low redshift (\citealt{castellano2025extreme}, Sect.~4.3 and Table~B.1), CEERS\_15937 at $z=4.91$, COSMOS\_31168 at $z=2.29$, COSMOS\_35731 at $z=3.66$, COSMOS\_76919 at $z=5.18$ and UDS\_56824 at $z=6.56$, four dusty star-forming galaxies and, in CEERS\_15937, a low-mass passive galaxy. For these we take the ASTRODEEP-JWST photometry, as for the five candidates of the same paper. The spectroscopic redshifts never enter the fits, and we compare them with the photometric results only afterwards.

The same filter transmission curves, taken from the EAZY filter library, are used in both fitting branches. We verify for every band that the curve spans its nominal pivot wavelength and that the pivot computed from the curve agrees with the nominal value to better than 10\%, since an incorrect or truncated filter curve in a single blue band can exclude every model above $z\simeq25$ through the extrapolation of the model SED to very short rest-frame wavelengths.

\section{Methods}
\label{sec:methods}

\subsection{Template fitting with EAZY}
\label{sec:eazy}

In the first branch we use EAZY \citep{brammer2008eazy} with the twelve Flexible Stellar Population Synthesis (FSPS) templates of the \texttt{tweak\_fsps\_QSF\_12\_v3} set, fitted as non-negative linear combinations at each redshift on a grid $0.01<z<50$ with $\Delta\ln(1+z)=0.005$. We switch off the magnitude prior and the UV-slope prior, add a 1\% systematic error in quadrature and use the EAZY template-error function \texttt{TEMPLATE\_ERROR.eazy\_v1.0}, and describe the likelihood in \cref{sec:likelihood}. {We fit once on the full grid and obtain the results for smaller $z_{\max}$ by truncating it, so that every value of $z_{\max}$ uses exactly the same likelihood. EAZY normalises $P(z)$ with the trapezoidal rule on its non-uniform redshift grid, and we use the same rule for all our integrals in $z$, with an interpolated grid point at $z_{\rm th}$.} The flat-redshift posterior is the EAZY $P(z)$ normalised on $z_{\min}<z<z_{\max}$, and the scale-factor posterior follows from \cref{eq:reweight}, which is exact on the grid. Our reference choices are $z_{\rm th}=10$ and $z_{\max}=40$. {We choose $z_{\max}=40$ because Lyman-$\alpha$ moves beyond the red edge of F444W at $z\simeq40$, so that no NIRCam band receives flux above this redshift, and we verify that the EAZY probability at $40<z<50$ is below $10^{-4}$ for every object. The EAZY templates span a fixed set of stellar populations and are not restricted to stellar ages younger than the age of the Universe at the trial redshift. For this reason we also test the high-redshift interpretation with a physical SED model, in which the stellar age is bounded by the age of the Universe at each redshift.}

\subsection{Physical SED modelling with GalaPy}
\label{sec:galapy}

In the second branch we use GalaPy \citep{ronconi2024galapy} to compute the model photometry and the likelihood. We model the star-formation history as a log-normal, {use the PARSEC simple stellar population (SSP) library of GalaPy} with nebular continuum and lines (\texttt{parsec22.NTL}), the GalaPy two-component dust model and the intergalactic medium (IGM) attenuation of \citet{inoue2014igm}, in a Planck 2018 cosmology \citep{planck2018params}. The model has sixteen free parameters, with the same priors for all objects. Besides redshift and stellar age (\cref{sec:age_prior}), these are the timescale and width of the star-formation history, its normalisation, the quenching time, the dust mass, the metallicity $Z_{\rm gxy}$, the fraction of dust in molecular clouds, their attenuation, size, number and escape time, the attenuation and size of the diffuse dust, and the polycyclic aromatic hydrocarbon (PAH) fraction. Their priors are uniform over broad ranges, in the logarithm for timescales, masses, sizes, attenuations and the star-formation normalisation, for example $10^6$--$10^{10.2}$\,yr for the star-formation timescale and $10^6$--$10^{14}\,M_\odot$ for the dust mass. Since the stellar library stops at $Z=0.02$, our metallicity prior in effect fixes the stellar metallicity at this value, and in \cref{app:metallicity} we show that a log-uniform metallicity prior inside the library changes the probabilities by at most 0.17 without affecting any classification. 

{We sample the posterior with the nested sampler nautilus \citep{skilling2006nested,lange2023nautilus}, which also estimates the Bayesian evidence. The sampler draws a number $u$ uniformly in $[0,1]$ for each parameter, and we map it onto the GalaPy parameter.} All parameters other than redshift and age are mapped linearly onto their ranges, as in GalaPy, while for the redshift we use
\begin{equation}
\begin{split}
z&=z_{\rm lo}+u\,(z_{\rm hi}-z_{\rm lo})\hspace{6.1em}\text{(flat in $z$)},\\
a&=a_{\rm hi}-u\,(a_{\rm hi}-a_{\rm lo}),\quad z=1/a-1\quad\text{(flat in $a$)},
\end{split}
\label{eq:prior_transform}
\end{equation}
with $a_{\rm lo}=1/(1+z_{\rm hi})$ and $a_{\rm hi}=1/(1+z_{\rm lo})$, so that a uniform draw in $a$ corresponds to $\pi(z)\propto(1+z)^{-2}$. We sample under both priors directly and do not reweight the GalaPy samples from one prior to the other. {Reweighting would be exact in principle, but a prior that moves weight into a part of the parameter space that the earlier run sampled sparsely leaves few effective samples, and the exact comparison between the two priors is in any case already provided by EAZY.} 

\subsubsection{Age prior}
\label{sec:age_prior}

GalaPy rejects any model whose stellar age exceeds the age of the Universe at the sampled redshift. If the age is drawn from a uniform prior in its logarithm with a fixed upper bound and the models older than the Universe are then rejected, the redshift prior is in effect multiplied by the allowed fraction of the age range. For a prior uniform in $\log_{10}(t_\star/{\rm yr})$ between 6 and 10.2, that is between 1\,Myr and about 16\,Gyr, this fraction is $[\log_{10}t_{\rm U}(z)-6]/(10.2-6)$. It is 0.81 at $z\simeq2.5$, where $t_{\rm U}\simeq2.6$\,Gyr, and 0.47 at $z\simeq31$, where $t_{\rm U}\simeq94$\,Myr, which are the redshifts of the two solutions of Capotauro. We instead draw $\log_{10}t_\star$ uniformly between its lower bound and $\log_{10}t_{\rm U}(z)$ at each trial redshift. {This conditional prior is normalised at every redshift, so that it leaves the redshift prior unchanged and the comparison between the two redshift priors is not mixed with an age effect. The truncated prior is equally valid, but it adds a redshift dependence of its own.} We verify the difference on Capotauro in \cref{app:age}.

\subsubsection{Region-split sampling and evidence combination}
\label{sec:regions}

{High-redshift solutions occupy a small part of the parameter space, so that a single run} over $z_{\rm min}<z<z_{\max}$ can miss them altogether. We therefore sample the low- and high-redshift regions, $R_{\rm low}=[10^{-4},z_{\rm th}]$ and $R_{\rm high}=[z_{\rm th},z_{\max}]$, in separate runs. Since the prior is normalised within each region, each run returns the region evidence
\begin{equation}
\mathcal{Z}_R(m)=\int d\bm{\theta}\,\mathcal{L}(\bm{\theta})\,\pi_m(\bm{\theta}\mid R)
\label{eq:region_evidence}
\end{equation}
for the redshift prior $m$ used in the sampling. The full-range quantities follow from the prior mass of each region, $\Pi_R(m)=\int_R dz\,\pi_m(z)\big/\int_{z_{\rm min}}^{z_{\max}}dz\,\pi_m(z)$, as
\begin{equation}
\begin{split}
&B_{\rm h/l}=\frac{\mathcal{Z}_{\rm high}}{\mathcal{Z}_{\rm low}},\qquad
\mathcal{O}_{\rm high/low}=B_{\rm h/l}\,\frac{\Pi_{\rm high}}{\Pi_{\rm low}},\\
&P(z>z_{\rm th})=\frac{\mathcal{O}_{\rm high/low}}{1+\mathcal{O}_{\rm high/low}},\qquad
\mathcal{Z}=\Pi_{\rm low}\mathcal{Z}_{\rm low}+\Pi_{\rm high}\mathcal{Z}_{\rm high},
\end{split}
\label{eq:region_combination}
\end{equation}
where $\Pi_{\rm high}/\Pi_{\rm low}$ are the prior odds of \cref{eq:prior_odds}. The full posterior is then the sum of the two region posteriors, weighted by $1-P(z>z_{\rm th})$ and $P(z>z_{\rm th})$. Each object therefore requires four independent runs, two regions under two priors. The sampling error of each region evidence is $\sigma(\ln\mathcal{Z})\simeq1/\sqrt{n_{\rm eff}}$, and with $n_{\rm eff}=5000$--17\,500 effective samples per run it gives $\sigma(\ln B_{\rm h/l})\le0.02$ and $\sigma(P)\le0.004$ for every object, much smaller than the distance of any object from the class boundaries. This is the statistical error of the sampling only, and it does not include possible systematic errors of the sampler.

\begin{figure*}
\centering
\includegraphics[width=\textwidth]{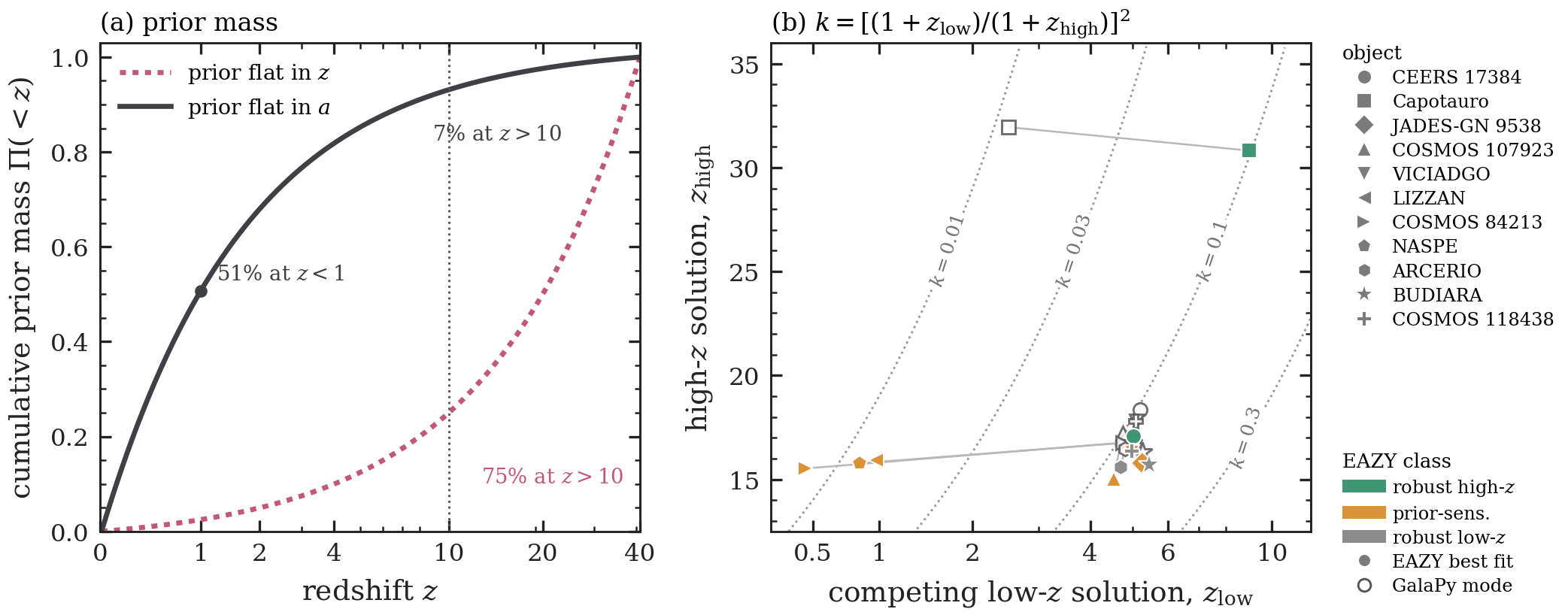}
\caption{We show the comparison of the two redshift priors. Panel (a) shows the cumulative prior mass on $0.01<z<40$ for priors flat in $z$ (rose, dotted) and flat in $a$ (charcoal, solid). The flat-$z$ prior places 75\% of its mass at $z>10$, the flat-$a$ prior 7\%, and half of the flat-$a$ mass lies at $z<1$. Panel (b) shows the redshift of the competing low-redshift solution against that of the high-redshift solution for each candidate, with the same symbols as in \cref{fig:planes}. Filled symbols are the EAZY best fits, coloured by EAZY class, and open symbols the GalaPy mode medians. Dotted lines are lines of constant two-mode factor $k=[(1+z_{\rm low})/(1+z_{\rm high})]^2$, by which the flat-$a$ prior multiplies the posterior odds (\cref{eq:k}). Capotauro is the square symbol.}
\label{fig:prior_odds}
\end{figure*}

\subsection{Likelihood and treatment of faint fluxes}
\label{sec:likelihood}

In both branches we compare the catalogue flux $f_i$ and its uncertainty $\sigma_i$ in each band $i$ with a model flux $m_i$, and we keep the sign of faint and negative fluxes. The two branches differ in how the model fluxes are built, in the variance $V_i$ assigned to each band and in how they deal with the parameters other than redshift, by taking the best fit or by integrating over them. We describe both likelihoods here, since the redshift prior of \cref{sec:measure} multiplies them in the same way.

In EAZY the model flux at each trial redshift is a non-negative combination of templates, $m_i(z,\bm{\alpha})=\sum_j\alpha_jA_{ij}(z)$ with $\alpha_j\ge0$, where $A_{ij}(z)$ is template $j$ redshifted, attenuated by the IGM and integrated through filter $i$. The variance includes the 1\% floor and the template-error function $T$ (amplitude 0.2) at the rest-frame wavelength, both applied only to positive fluxes,
\begin{equation}
V_i(z)=\sigma_i^2+\big[0.01\max(f_i,0)\big]^2+\big[T\big(\tfrac{\lambda_i}{1+z}\big)\max(f_i,0)\big]^2 .
\label{eq:eazy_var}
\end{equation}
With the best non-negative coefficients at each redshift,
\begin{equation}
\begin{gathered}
\chi^2(z)=\min_{\bm{\alpha}\ge0}\sum_{i\in\mathcal{U}}\frac{\big[f_i-m_i(z,\bm{\alpha})\big]^2}{V_i(z)},\\
\ln\mathcal{L}(z)=-\frac{\chi^2(z)}{2}-\frac{1}{2}\sum_{i\in\mathcal{U}}\ln V_i(z)+{\rm const},
\end{gathered}
\label{eq:eazy_like}
\end{equation}
with $\mathcal{U}$ the bands used in the fit. This is the complete log-probability that EAZY stores at each redshift (\texttt{compute\_lnp}), including the redshift-dependent normalisation of the variance, and we use it as it is. This profile likelihood takes the place of $\mathcal{L}(z)$ in \cref{eq:pz_general}, since EAZY keeps the best template combination at each redshift instead of integrating over the coefficients.

In GalaPy the model fluxes $m_i(z,\bm{\theta})$ follow from the physical SED with parameters $\bm{\theta}$ (\cref{sec:galapy}). The variance contains only the catalogue uncertainty and the same 1\% floor, without a template-error term, and since it does not depend on the parameters the likelihood is
\begin{equation}
\ln\mathcal{L}(\bm{F}\mid z,\bm{\theta})=-\frac{1}{2}\sum_{i\in\mathcal{U}}\frac{\big[f_i-m_i(z,\bm{\theta})\big]^2}{\sigma_i^2+(0.01f_i)^2}+{\rm const}.
\label{eq:galapy_like}
\end{equation}
The nested sampler integrates this likelihood over $\bm{\theta}$, so that GalaPy returns the marginal likelihood $\mathcal{L}(z)$ of \cref{eq:pz_general}, whereas EAZY keeps the best template combination at each redshift.

 We compare three treatments of the bands with $|f_i/\sigma_i|<2$, which contribute to the $\chi^2$ as 
\begin{equation}
\chi^2_i=\begin{cases}
\big(f_i-m_i\big)^2/V_i & \text{measured flux (fiducial)},\\[2pt]
m_i^2/\sigma_i^2 & \text{zero flux},\\[2pt]
0 & \text{omitted band},
\end{cases}
\label{eq:treatments}
\end{equation}
while all other bands keep the measured contribution.
Measured fluxes keep the data as given, including negative values, and are our fiducial choice. The zero-flux test substitutes $f_i=0$ at the catalogue uncertainty $\sigma_i$. An omitted band drops out of both sums in \cref{eq:eazy_like}. In bands blueward of the Lyman break, a high-redshift solution generally predicts $m_i\simeq0$. The measured-flux treatment therefore penalises that solution when the measured flux differs from zero. The zero-flux test penalises models that predict non-zero flux in those bands. An $N\sigma$ upper limit, with zero flux and uncertainty $N\sigma_i$, contributes $m_i^2/(N\sigma_i)^2$, which lies between our zero-flux ($N=1$) and omitted ($N\to\infty$) cases. {When only an upper limit $f_{\rm lim}$ is reported, the likelihood of that band is the probability that the flux lies below the limit,} $\Phi[(f_{\rm lim}-m_i)/\sigma_i]$, with $\Phi$ the standard normal cumulative distribution \citep[Appendix~A]{sawicki2012sedfit}. For example, \citet{donnan2026capers} report the deep F090W and F150W imaging of CAPERS-UDS-z13 as $2\sigma$ upper limits (their Appendix~B). {Since our catalogues give a measured flux and uncertainty in every band, we do not need to adopt this form.} We compare the three treatments with EAZY only (\cref{sec:res_likelihood,app:discovery}), and all GalaPy results use measured fluxes.

\section{Redshift versus scale-factor priors}
\label{sec:measure}

{We start from the likelihood of the observed fluxes $\bm{F}$ given a redshift and a set of SED parameters $\bm{\theta}$, so that the marginal redshift posterior is}
\begin{equation}
P(z\mid\bm{F})\propto\pi(z)\int d\bm{\theta}\,\mathcal{L}(\bm{F}\mid z,\bm{\theta})\,\pi(\bm{\theta}\mid z)\equiv\pi(z)\,\mathcal{L}(z),
\label{eq:pz_general}
\end{equation}
where $\mathcal{L}(z)$ is the marginal likelihood of the redshift. A prior flat in a variable $u(z)$ corresponds to $\pi(z)\propto|du/dz|$, and for the two priors we consider this gives
\begin{equation}
\pi_z(z)={\rm const}\quad\text{(flat in $z$)},\qquad \pi_a(z)\propto(1+z)^{-2}\quad\text{(flat in $a$)}.
\label{eq:priors}
\end{equation}
Within the matter-dominated era $a\propto t^{2/3}$, so that a prior flat in $a$ weights redshift intervals roughly in proportion to the growth of the scale factor, whereas a prior flat in $z$ assigns the same weight to every unit of redshift however compressed it is in cosmic time. Note that neither prior is a model of the galaxy population, and we use them as two reference priors. A prior flat in cosmic time has density $|dt/dz|\propto(1+z)^{-5/2}$ during matter domination and therefore lies outside our adopted class $0\le n\le2$. Since switching from one prior to the other changes the coordinate in which the prior is flat, and multiplies the prior density by the Jacobian $|da/dz|=(1+z)^{-2}$, we refer to this switch as a change of measure.

A flat prior density is not invariant under a change of parameter, and the invariant prior of \citet{jeffreys1946invariant} depends on the likelihood itself, so we do not regard the flat-$a$ prior as an objective or non-informative choice. {We use the two priors instead to test how sensitive the results are to the prior, as recommended for conclusions based on the Bayesian evidence} \citep{kass1995bayes,trotta2008bayes}.

\subsection{Prior odds and the upper redshift bound}
\label{sec:prior_odds}

For a given threshold $z_{\rm th}$ on a grid $z_{\rm min}<z<z_{\max}$ the prior odds of the high-redshift region can be written as
\begin{equation}
\mathcal{O}^{\rm prior}_z=\frac{z_{\max}-z_{\rm th}}{z_{\rm th}-z_{\rm min}},\qquad
\mathcal{O}^{\rm prior}_a=\frac{(1+z_{\rm th})^{-1}-(1+z_{\max})^{-1}}{(1+z_{\rm min})^{-1}-(1+z_{\rm th})^{-1}}.
\label{eq:prior_odds}
\end{equation}
The flat-redshift odds grow linearly with $z_{\max}$ and diverge for an unbounded grid, while the scale-factor odds converge to $1/z_{\rm th}$ for $z_{\rm min}\to0$ and $z_{\max}\to\infty$. For $z_{\rm th}=10$ (which we adopt throughout this analysis), $z_{\rm min}=0.01$ and $z_{\max}=40$ we find $\mathcal{O}^{\rm prior}_z=3.0$ and $\mathcal{O}^{\rm prior}_a=0.074$, a factor of 41 between the two (see \cref{fig:zmax} in \cref{app:zmax}). In terms of prior mass, the flat-redshift prior places 75\% of its weight above $z=10$ and the scale-factor prior only 7\%, while half of the scale-factor mass lies at $z<1$ (\cref{fig:prior_odds}a), and this affects the final inference for candidates whose low-redshift solution lies at $z\sim1$.

The posterior, however, is only sensitive to the upper bound where the likelihood is non-zero. If $\mathcal{L}(z)$ vanishes well below $z_{\max}$, extending the grid changes the prior odds but not the posterior, as the added redshift range has zero likelihood. A dependence of $P(z>z_{\rm th})$ on $z_{\max}$ is therefore a property of the candidate, which signals a likelihood that is still non-zero at the edge of the grid, and we use it as a flag rather than as a selection statistic.

\begin{figure*}
\centering
\includegraphics[width=\textwidth]{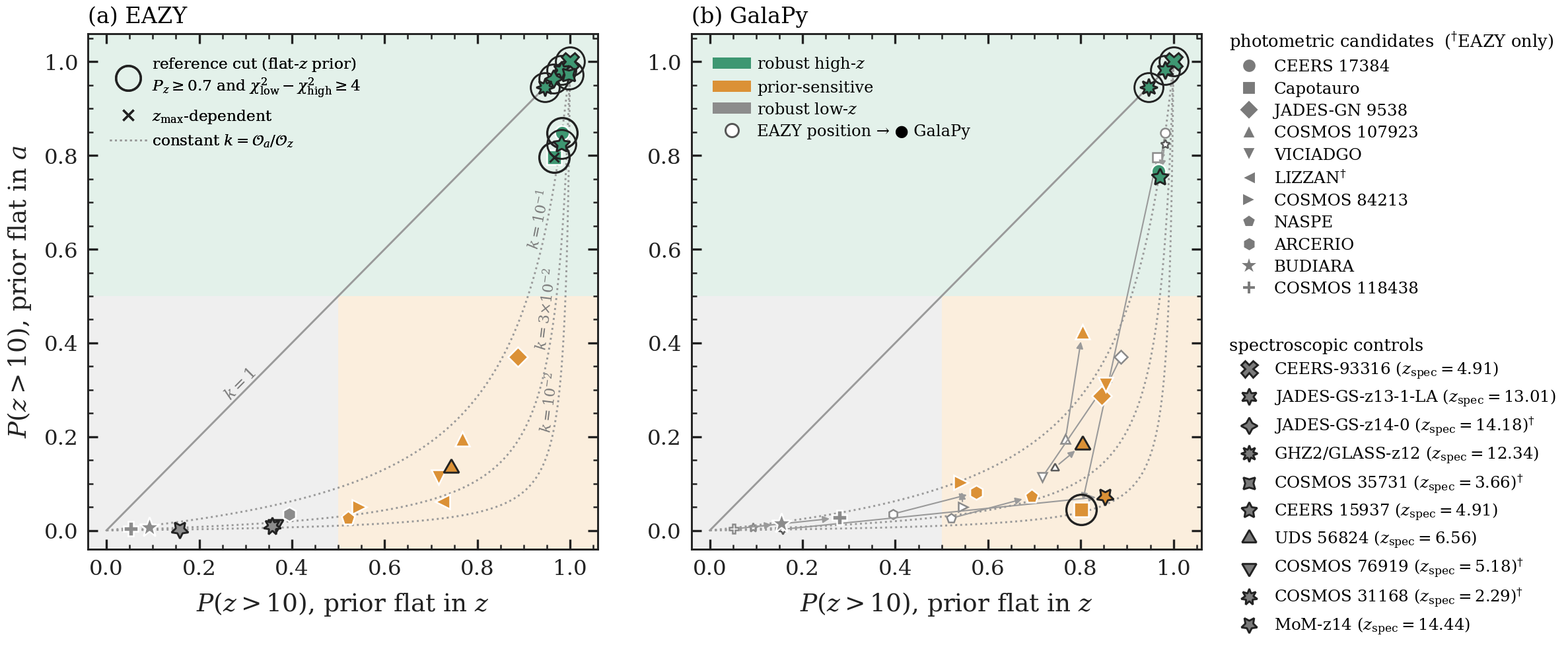}
\caption{\protect{Selection planes for the two redshift priors.} Each candidate is placed at its $P(z>10)$ under the prior flat in $z$ (horizontal) and flat in $a$ (vertical), with a distinct symbol per object and the colour of its class (\cref{sec:classification}), where robust high-$z$ denotes the objects that are robust within the prior class. Panel (a) shows EAZY and panel (b) shows GalaPy with the conditional age prior, where small open symbols and arrows mark the EAZY position of each object. Shaded regions mark the three classes, dotted curves are lines of constant odds ratio $k$, large open circles mark the operational reference cut ($P_z\ge0.7$ under the flat-$z$ prior and $\Delta\chi^2=\chi^2_{\rm low}-\chi^2_{\rm high}\ge4$ between the best fits, so that an object can fail it in one code and pass it in the other) and the cross marks the $z_{\max}$-dependent candidate. The spectroscopic controls (\cref{sec:res_control}) are shown with dark-edged symbols. Controls coincident at $P_z=P_a=1$ are spread slightly along the diagonal near $(1,1)$ for visibility, so no displayed point enters the forbidden region $P_a>P_z$. For LIZZAN and the controls JADES-GS-z14-0, COSMOS\_31168, COSMOS\_35731 and COSMOS\_76919, whose GalaPy fits did not converge, we show only the EAZY result (\cref{sec:res_galapy,sec:res_control}).}
\label{fig:planes}
\end{figure*}

\subsection{Posterior odds under a change of measure}
\label{sec:post_odds}

Since the two priors differ only in their redshift dependence, the posteriors are related exactly by
\begin{equation}
P_a(z\mid\bm{F})=\frac{P_z(z\mid\bm{F})\,(1+z)^{-2}}{\int dz'\,P_z(z'\mid\bm{F})\,(1+z')^{-2}},
\label{eq:reweight}
\end{equation}
as long as $\pi(\bm{\theta}\mid z)$ is kept unaltered under both priors. For a posterior with two narrow modes at $z_{\rm low}$ and $z_{\rm high}$ the high-to-low posterior odds therefore change by
\begin{equation}
k\equiv\frac{\mathcal{O}_a}{\mathcal{O}_z}\simeq\left(\frac{1+z_{\rm low}}{1+z_{\rm high}}\right)^2,
\label{eq:k}
\end{equation}
which is $\simeq0.1$ for $z_{\rm low}\simeq5$ and $z_{\rm high}\simeq17$ and $\simeq0.01$ for $z_{\rm low}\simeq2.5$ and $z_{\rm high}\simeq32$. The factor $k$ thus depends on the location of the competing solution as much as on that of the high-redshift one, as \cref{fig:prior_odds}b shows for our sample, where most candidates lie {close to the two-mode value $k\simeq0.1$}. For broad or multimodal low-redshift solutions $k$ deviates from \cref{eq:k}, and we always compute it from the full posteriors. {The change of prior acts on the probability contained in each mode.} Multiplying by a redshift-dependent prior can also shift the peak of a mode, and this shift is negligible only for narrow modes. Changing only the variable in which a fixed posterior is plotted can move the density maximum but leaves each regional probability unchanged. {In \cref{fig:examples,fig:galapy_examples,fig:controls,fig:eazy_examples} we show} $P(z)$ per unit redshift and $a\,P(a)=dP/d\ln a$ on a logarithmic axis, so that equal areas correspond to equal probabilities.

Note that the two priors are in fact endpoints of the one-parameter family $\pi_n(z)\propto(1+z)^{-n}$, with $n=0$ for flat $z$, $n=1$ for flat $\ln(1+z)$ and $n=2$ for flat $a$. Let $\mathcal{O}_n$ be the posterior odds of the high region. Differentiation under the two region integrals gives
\begin{equation}
\frac{d\ln\mathcal{O}_n}{dn}=-\left[\langle\ln(1+z)\rangle_{{\rm high},n}-\langle\ln(1+z)\rangle_{{\rm low},n}\right]<0.
\label{eq:n_monotonic}
\end{equation}
Every redshift in the high region exceeds every redshift in the low region, so the inequality holds for any posterior shape with non-zero mass in both regions and the probability $P_n=\mathcal{O}_n/(1+\mathcal{O}_n)$ therefore also decreases monotonically. Over the adopted class $0\le n\le2$, its exact lower and upper bounds are consequently $P_a$ and $P_z$, respectively. For two narrow modes the change relative to $n=0$ is $k_n\simeq[(1+z_{\rm low})/(1+z_{\rm high})]^n=k^{n/2}$. The family is proper without an upper redshift bound only for $n>1$. We choose $n=2$ as the class boundary because it corresponds to the prior flat in the scale factor, not because it is uniquely non-informative. Robustness in our analysis and throughout this text refers only to this explicitly chosen class.

Finally, the posterior odds can be written as $\mathcal{O}=B_{\rm h/l}\,\mathcal{O}^{\rm prior}$, where $B_{\rm h/l}=\mathcal{Z}_{\rm high}/\mathcal{Z}_{\rm low}$ is the ratio of the evidences of the two regions, each computed with the prior normalised within the region. This region-averaged Bayes factor contains an Occam factor given by the width of the high-redshift region, and it therefore depends on $z_{\max}$ even when the likelihood vanishes there. For this reason we classify candidates through $P(z>z_{\rm th})$ and report $B_{\rm h/l}$ only as a diagnostic.

\subsection{Classification}
\label{sec:classification}

We classify each candidate from $P_z\equiv P(z>z_{\rm th})$ under the prior flat in $z$ and $P_a$ under the prior flat in $a$. A candidate is \emph{robust high-$z$} if $P_a\ge0.5$, \emph{prior-sensitive} if $P_z\ge0.5>P_a$, and \emph{robust low-$z$} otherwise. In \cref{app:zth} we repeat this classification with EAZY for $z_{\rm th}=8$, 12 and 15. \Cref{eq:n_monotonic} makes the first condition equivalent to passing the probability threshold for every prior within the adopted class $0\le n\le2$. This classification is conditional on the adopted SED and noise models and is not a calibrated statement of purity or correctness. In terms of the odds under the two priors, $P_a\ge0.5$ is equivalent to $P_z\ge1/(1+k)$, which requires $P_z\gtrsim0.91$ for $k=0.1$ and $P_z\gtrsim0.99$ for $k=0.01$. More generally a cut $P_n\ge p_{\rm cut}$ throughout the class is equivalent to $P_a\ge p_{\rm cut}$, or to $\ln B_{{\rm h/l},a}\ge\ln[p_{\rm cut}/(1-p_{\rm cut})]-\ln\mathcal{O}^{\rm prior}_a$. A robust low-$z$ candidate has $P_n\le P_z<0.5$ for every prior of the class. For comparison we also define an operational reference cut motivated by the integrated-probability and fit-quality criteria used in high-redshift searches \citep{castellano2025extreme,gandolfi2025dropouts}. It requires $P_z\ge0.7$ together with $\Delta\chi^2\equiv\chi^2_{\rm low}-\chi^2_{\rm high}\ge4$ between the best solutions below and above $z_{\rm th}$. These numerical thresholds are a benchmark chosen for this analysis rather than a universal or calibrated literature standard. Finally, we flag a candidate as $z_{\max}$-dependent if $P(z>z_{\rm th})$ changes by more than 0.05 for $20\le z_{\max}\le50$. The ten spectroscopic controls (\cref{sec:res_control}) {test how the selection can fail, but they are too few and too varied to calibrate the classes, so we keep $\Delta\chi^2$ as a separate diagnostic rather than include it in the classification.}

\section{Results}
\label{sec:results}

In \cref{fig:planes} we summarise the main classification results, and \cref{app:tables} gives the full results for every object. Each candidate is placed in the plane of its high-redshift probability under the two priors, for EAZY in panel (a) and for GalaPy in panel (b), with the same symbol for each object in both panels. Candidates on the diagonal would be insensitive to the prior, and the curves of constant $k=\mathcal{O}_a/\mathcal{O}_z$ show how far below it the change of prior moves them.

\subsection{EAZY}
\label{sec:res_eazy}

\Cref{tab:eazy_master} and \cref{fig:planes}a summarise the EAZY results. We find that using the flat-redshift prior eight of the eleven candidates have $P_z>0.5$, and two, CEERS\_17384 and Capotauro, also pass the operational reference cut. Under the scale-factor prior only these two objects obtain $P_a\ge0.5$ ($P_a=0.85$ and 0.80), while six candidates become prior-sensitive, with $P_a$ between 0.03 and 0.37, and three favour low redshift. {For ARCERIO and BUDIARA this preference comes from faint positive fluxes in their blue bands, and it turns into a high-redshift preference, as found by \citet{gandolfi2025dropouts}, when these fluxes are treated as upper limits (\cref{sec:res_likelihood}).} The objects scatter between the curves of constant odds ratio $k=10^{-1}$ and $10^{-2}$, with measured values $k=0.025$--$0.14$. The two-mode estimate of \cref{eq:k} reproduces these values within a factor of about two for most candidates, and fails by up to a factor of six for COSMOS\_84213, where the low-redshift solution is broad or multimodal.

 Reweighting the same grids over the family $\pi_n$ confirms the monotonic decrease of \cref{eq:n_monotonic} for all twenty-one objects, and six candidates cross $P_n=0.5$ within the class (\cref{app:nfamily}).

\begin{figure*}
\centering
\includegraphics[width=0.85\textwidth]{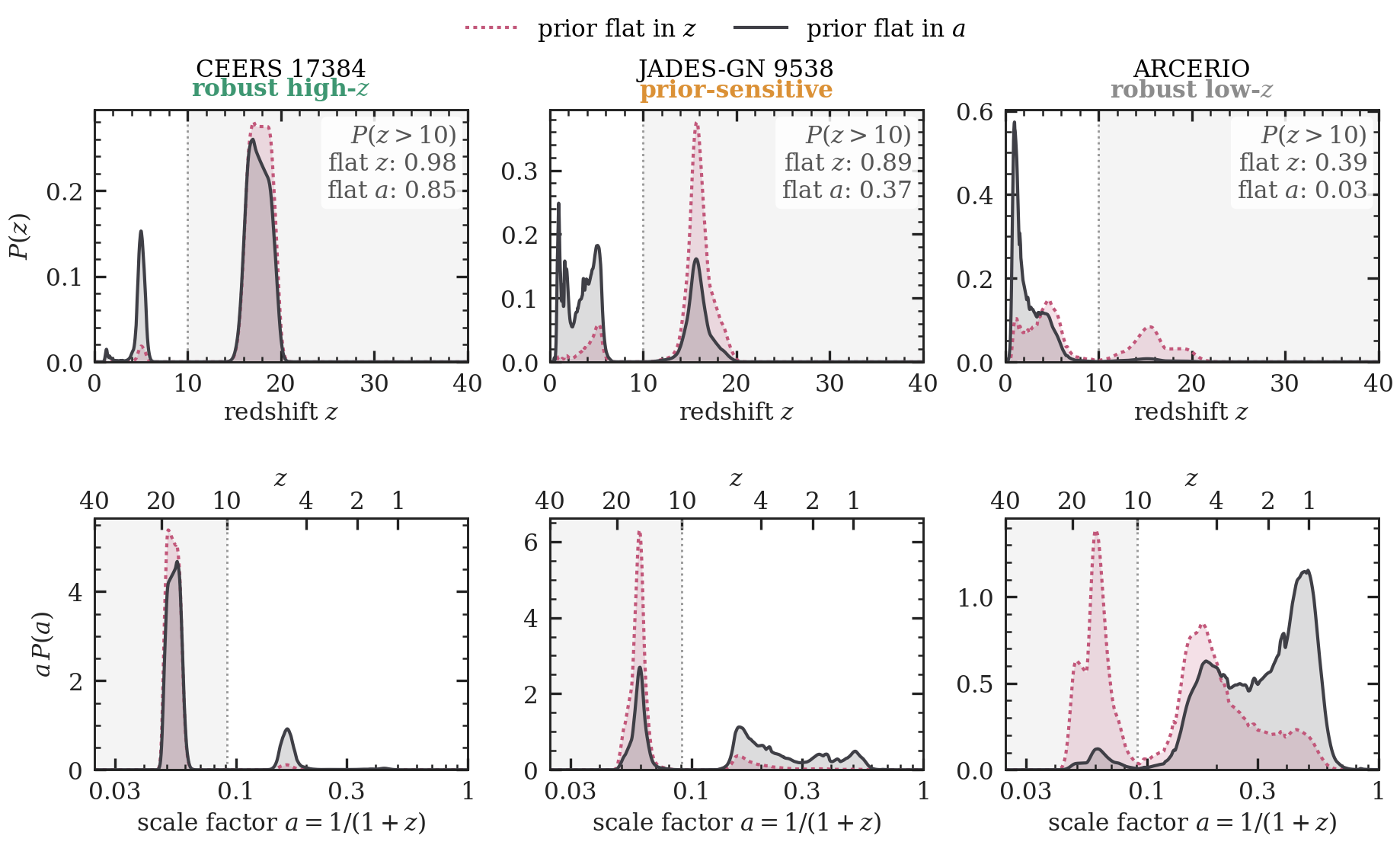}
\caption{Redshift posteriors of one candidate per class from EAZY under the prior flat in $z$ (rose, dotted) and flat in $a$ (charcoal, solid). The upper panels show $P(z)$ per unit redshift. The lower panels show $a\,P(a)=dP/d\ln a$ on a logarithmic axis, so that equal areas correspond to equal probabilities. The grey band marks $z>10$.}
\label{fig:examples}
\end{figure*}

In \cref{fig:examples} we show one candidate per class to demonstrate the behaviour under the two priors. For CEERS\_17384 the low-redshift alternative at $z\simeq5$ carries little likelihood, and the change of prior hardly moves the probability of the high-redshift mode. For JADES-GN\_9538 the high-redshift peak is the most prominent feature of $P(z)$, but the low-redshift solutions at $z\simeq1$--$6$ gain enough weight under the scale-factor prior to reduce $P(z>10)$ from 0.89 to 0.37. ARCERIO, on the other hand, already favours low redshift under the flat-redshift prior when its faint blue fluxes are used as measured.

The dependence on $z_{\max}$ is weak for all candidates except Capotauro (\cref{app:zmax}). For ten objects $P(z>10)$ changes by less than 0.015 for $20\le z_{\max}\le50$, since their likelihood vanishes well below $z=20$. At $z_{\max}=20$ the grid truncates Capotauro's principal mode near $z\simeq30$, so that this bound is simply too low for Capotauro, rather than an indication that its probabilities depend on a distant upper bound. Its probabilities rise from $P_z=0.73$ to 0.97 and from $P_a=0.59$ to 0.80 between $z_{\max}=20$ and 40, and above $z_{\max}=40$ they do not change. {The choice of threshold changes the probabilities more than the classes.} For Capotauro $P_a$ changes from 0.98 at $z_{\rm th}=8$ to 0.68 at $z_{\rm th}=12$, while its class is unchanged (\cref{app:zth}).

\subsection{GalaPy}
\label{sec:res_galapy}

We show the results of the GalaPy fits in \Cref{tab:galapy_master} and \cref{fig:planes}b {with the conditional age prior}. The low-redshift run of LIZZAN did not converge, because its photometry, with F356W brighter than both neighbouring bands, admits only very narrow emission-line solutions at low redshift, and for LIZZAN we therefore use only EAZY. For every candidate the high-redshift mode lies at $z\simeq16.3$--$18.4$, close to their respective EAZY solutions, except for Capotauro, whose high-redshift mode lies at $z=31.9\pm0.8$ (EAZY peak $z=30.8$). The low-redshift modes lie at $z\simeq4.8$--$5.3$, except again for Capotauro at $z\simeq2.5$. {Under the flat-redshift prior eight of the ten candidates have $P_z>0.5$, as in EAZY.} Using the scale-factor prior only CEERS\_17384 remains robust, with $P_z=0.97$ and $P_a=0.77$, seven candidates are prior-sensitive with $P_a=0.04$--$0.42$, and BUDIARA and COSMOS\_118438 favour low redshift, still consistent with EAZY. The operational reference cut selects only Capotauro, {because in GalaPy the best low-redshift fit of CEERS\_17384 is worse by only $\Delta\chi^2=2.3$, below the $\Delta\chi^2\geq4$ that the cut requires.}

In \Cref{fig:galapy_examples} we show the GalaPy fits of one candidate per class, CEERS\_17384, JADES-GN\_9538 and BUDIARA, and \cref{app:eazy_examples} shows the EAZY fits of the same objects, for comparison. For CEERS\_17384 the high-redshift solution at $z\simeq18.4$ is preferred over the $z\simeq5$ alternative under both priors ($\ln B_{\rm h/l}=+2.3$ and $+3.8$). For JADES-GN\_9538 the best fits above and below $z=10$ are nearly equally good ($\chi^2=9.5$ at $z\simeq15.4$ and 10.0 at $z\simeq4.9$), the region evidences are close ($\ln B_{\rm h/l}=+0.6$), and the high-redshift mode dominates only through the flat-redshift prior odds, so that $P(z>10)$ drops from 0.85 to 0.29 under the scale-factor prior. For BUDIARA the best low-redshift fit at $z\simeq5.8$ ($\chi^2=1.4$) is better than the best high-redshift fit at $z\simeq16$ ($\chi^2=6.3$), and the low-redshift region is favoured under both priors ($\ln B_{\rm h/l}=-2.8$ and $-1.6$), with $P_z=0.15$ and $P_a=0.015$. Under the scale-factor prior a second low-redshift solution at $z\simeq1$ appears in $P(z)$, as for most prior-sensitive candidates. Capotauro illustrates the role of the competing solution (\cref{fig:prior_odds}b and \cref{tab:galapy_master}), where its best GalaPy fit is a young, almost dust-free population at $z\simeq31$ with $\chi^2=4.5$, as good as the EAZY fit, while the best low-redshift fit, a dusty red continuum at $z\simeq2.5$, has $\chi^2=11.1$. Despite this likelihood ratio of $\sim30$, the region-averaged Bayes factor is only $\ln B_{\rm h/l}=+0.29$ under the flat-redshift prior, because the high-redshift solution occupies a small part of the physical parameter space (young age, little dust and a short star-formation timescale), {whereas acceptable low-redshift fits span a much wider range of parameters.} The flat-redshift prior odds of 3.0 then give $P_z=0.80$. Under the scale-factor prior the competing solution at $z\simeq2.5$ gives $k=0.012$, close to the two-mode value $[(1+2.5)/(1+31.9)]^2=0.011$, and $P_a$ drops to 0.045. In EAZY the competing solution lies at $z\simeq9$ and $k=0.14$, which allows the same high-redshift fit to survive the change of prior.

\subsection{Comparison of the two branches}
\label{sec:res_compare}

The arrows in \cref{fig:planes}b and \cref{tab:eazy_vs_galapy} compare the two branches. Under the flat-redshift prior the two codes agree to within 0.2 in $P_z$ for nine of the ten candidates, the exception being COSMOS\_118438 ($P_z=0.28$ in GalaPy against 0.05 in EAZY), and GalaPy also assigns a higher $P_z$ to ARCERIO (0.57 against 0.39). Under the scale-factor prior the codes agree on the robust status of CEERS\_17384 and on the prior-sensitive status of JADES-GN\_9538, COSMOS\_107923, VICIADGO, COSMOS\_84213 and NASPE. They differ on Capotauro, robust with EAZY and prior-sensitive with GalaPy, because the competing galaxy solution lies at different redshifts in the two model families. This exposes sensitivity to the competing galaxy solutions but does not establish the physical nature of Capotauro. The discovery analysis likewise considered multiple physical interpretations \citep{gandolfi2025capotauro}. They also differ on ARCERIO, which moves from robust low-$z$ to prior-sensitive. In all cases the scale-factor prior moves the candidates in the same direction and by similar factors, $k=0.025$--$0.18$ in both codes, except for Capotauro in GalaPy ($k=0.012$). The classification under the flat-redshift prior alone, or under the operational reference cut, cannot reveal these differences.

\begin{table}
\caption{$P(z>10)$ and class from the two branches.}
\label{tab:eazy_vs_galapy}
\centering
\footnotesize
\setlength{\tabcolsep}{3pt}
\begin{tabular}{l c c l c c l}
\hline\hline
 & \multicolumn{3}{c}{EAZY} & \multicolumn{3}{c}{GalaPy} \\
Object & $P_z$ & $P_a$ & class & $P_z$ & $P_a$ & class \\
\hline
CEERS\_17384 & 0.98 & 0.85 & R & 0.97 & 0.77 & R \\
Capotauro & 0.97 & 0.80 & R & 0.80 & 0.04 & S \\
JADES-GN\_9538 & 0.89 & 0.37 & S & 0.85 & 0.29 & S \\
COSMOS\_107923 & 0.77 & 0.19 & S & 0.80 & 0.42 & S \\
VICIADGO & 0.72 & 0.11 & S & 0.85 & 0.31 & S \\
LIZZAN & 0.72 & 0.06 & S & \multicolumn{3}{c}{--} \\
COSMOS\_84213 & 0.55 & 0.05 & S & 0.54 & 0.10 & S \\
ARCERIO & 0.39 & 0.03 & L & 0.57 & 0.08 & S \\
NASPE & 0.52 & 0.03 & S & 0.69 & 0.07 & S \\
BUDIARA & 0.09 & 0.01 & L & 0.15 & 0.01 & L \\
COSMOS\_118438 & 0.05 & $<$0.01 & L & 0.28 & 0.03 & L \\
\hline
\end{tabular}
\tablefoot{Classes follow Sect.~\ref{sec:classification}. R is robust high-$z$ ($P_a\geq0.5$), S is prior-sensitive ($P_z\geq0.5>P_a$) and L is robust low-$z$ ($P_z<0.5$).}
\end{table}

\subsection{Spectroscopic control sample}
\label{sec:res_control}

 {We fit the spectroscopic controls with the same setup as the candidate sample (\cref{tab:spec_control}). For four controls $P_z$ and $P_a$ round to 1.00 in every completed fit, with $\Delta\chi^2\ge46$ between the best solutions above and below $z=10$, and the change of prior moves their GalaPy high-redshift medians by at most 0.21, and by $\lesssim0.002$ for CEERS-93316 and GHZ2. These four objects thus show that a decisive likelihood gives the same result under both priors. Note that $\Delta\chi^2$ compares only the two best fits, whereas the odds of \cref{eq:k} compare the integrated probabilities.}

Note, however, that a decisive likelihood is not necessarily a correct one, as the comparison with the spectroscopic redshifts shows. JADES-GS-z14-0 gives the cleanest recovery, with an EAZY posterior median $z=14.14$ and a 68\% interval $14.06<z<14.22$ around the [O\,{\sc iii}] redshift $z=14.1793$ \citep{schouws2025z14}. For GHZ2 GalaPy gives $z_{\rm high}=12.27^{+0.14}_{-0.13}$, which contains $z=12.342$, whereas the narrower EAZY interval around $z=11.97$ does not. For JADES-GS-z13-1-LA both codes place the object securely at high redshift, but on opposite sides of the systemic $z=13.01$, with $z=12.65^{+0.21}_{-0.16}$ in EAZY and $z=14.14^{+1.04}_{-0.84}$ in GalaPy, and its best low-redshift GalaPy solution at $z\simeq3.5$ is disfavoured by $\Delta\chi^2=125.2$. CEERS-93316 provides the negative control, since both codes favour its $z\simeq16$ solution with $P_z=P_a=1.00$. GalaPy does find a low-redshift mode at $z\simeq5.05$, close to the spectroscopic $z=4.912$, albeit disfavouring it by $\Delta\chi^2=53.1$.

{The five CAPERS interlopers are F200W-dropouts with marginal detections in their blue bands, as are the five faint F200W-dropouts of our candidate sample, so that they test the selection in the same regime.} With measured fluxes EAZY places COSMOS\_76919 and COSMOS\_31168 at low redshift ($P_z=0.36$, $P_a=0.01$), with posterior medians $z\simeq5.8$, close to the spectroscopic $z=5.18$ for the first but not for COSMOS\_31168 at $z=2.29$. UDS\_56824 ($z_{\rm spec}=6.56$) is prior-sensitive in both codes ($P_z=0.74$ and 0.80, $P_a=0.13$ and 0.18), so that it would pass a flat-$z$ selection but not one based on $P_a$. CEERS\_15937 and COSMOS\_35731 remain robust false positives in EAZY ($P_a=0.82$ and 0.97), and GalaPy also keeps CEERS\_15937 robust ($P_a=0.75$). The scale-factor runs of COSMOS\_31168, COSMOS\_35731 and COSMOS\_76919 did not converge in GalaPy, and for these we use only EAZY.

\begin{figure*}
\centering
\includegraphics[width=0.86\textwidth]{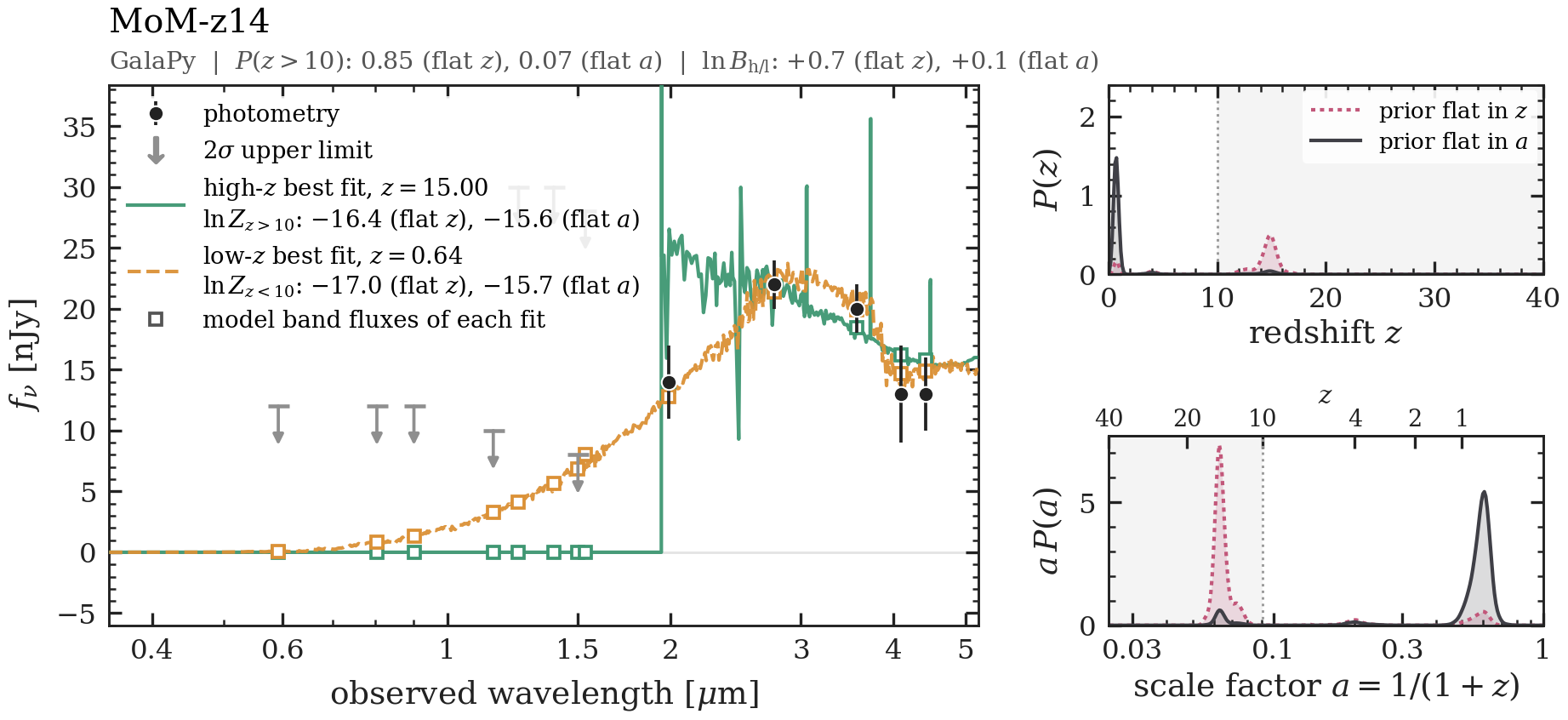}\\[2pt]
\includegraphics[width=0.86\textwidth]{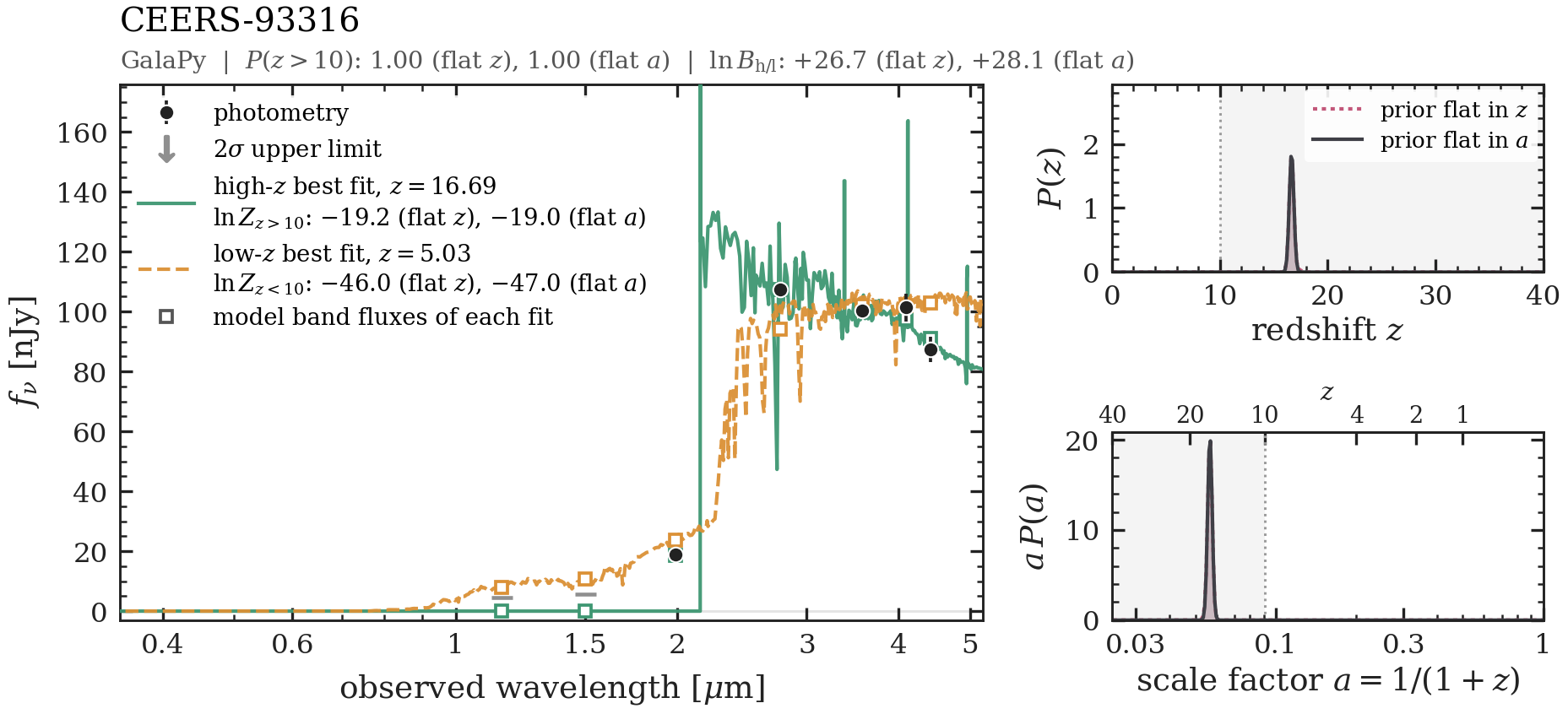}
\caption{{GalaPy fits of two spectroscopic controls, shown similar to \cref{fig:galapy_examples}. The upper panels show MoM-z14 ($z_{\rm spec}=14.44$), the only confirmed high-redshift control in the prior-sensitive regime, with nearly equal best fits at $z\simeq15.0$ and $z\simeq0.64$. The lower panels show the interloper CEERS-93316 ($z_{\rm spec}=4.912$), whose high-redshift solution at $z\simeq16.7$ is decisive but incorrect.}}
\label{fig:controls}
\end{figure*}

 MoM-z14 is the only confirmed high-redshift control that is prior-sensitive in GalaPy, and in \cref{fig:controls} we show its GalaPy fit together with that of CEERS-93316. With the EAZY templates the high-redshift solution cannot reproduce the drop in flux between F356W and the two reddest bands, and the best fit is a red galaxy at $z\simeq0.6$, with $\Delta\chi^2=-7.3$ and $P_z=0.16$. GalaPy reproduces this drop better and recovers a high-redshift mode at $z=14.78^{+0.63}_{-0.93}$ that contains $z_{\rm spec}=14.44$, but its best fits above and below $z=10$ remain almost equally good, with $\chi^2=6.8$ at $z\simeq15.0$ and 5.0 at $z\simeq0.64$. The flat-redshift prior odds then give $P_z=0.85$, which the scale-factor prior lowers to $P_a=0.07$, so that a rule based on $P_a\ge0.5$ alone would reject this confirmed galaxy. {The operational reference cut ($P_z\ge0.7$ and $\Delta\chi^2\ge4$, \cref{sec:classification}) does no better for the controls. It selects the four decisive objects in every completed fit, including the interloper CEERS-93316, and in EAZY also the interlopers CEERS\_15937 and COSMOS\_35731, while it rejects MoM-z14} in both codes because its best low-redshift fit is better than its best high-redshift one ($\Delta\chi^2=-7.3$ in EAZY and $-1.8$ in GalaPy).

\subsection{Treatment of faint fluxes}
\label{sec:res_likelihood}

\Cref{tab:nondetections} in \cref{app:discovery} shows how the three treatments of \cref{sec:likelihood} change the EAZY probabilities of all candidates and controls. This choice is also what separates our fiducial results from the high-redshift EAZY solutions of \citet{gandolfi2025dropouts} for the F200W-dropouts. With measured fluxes ARCERIO and BUDIARA are robust low-$z$ in our analysis and VICIADGO is prior-sensitive, because their faint but positive fluxes below 2.1\,$\mu$m, up to $+1.8\sigma$ in single bands, count against a Lyman-break solution that predicts no flux there. When we instead set these fluxes to zero and keep their uncertainties, as for upper limits, all three favour high redshift under the flat-$z$ prior ($P_z=0.81$, 0.93 and 0.98), and $P(z>15)$ becomes $0.76$, $0.91$ and $0.97$, close to the published 0.78--0.95, $>0.99$ and $>0.99$ (\cref{app:discovery}). In principle our analysis therefore recovers the published high-redshift solutions when the faint fluxes are treated as upper limits, and the robust low-$z$ class of ARCERIO and BUDIARA holds only for the measured fluxes that we adopt as our fiducial choice. With either treatment the scale-factor prior lowers their odds by a similar factor, $k\simeq0.04$--0.07, so that with zero flux ARCERIO and BUDIARA are prior-sensitive and VICIADGO is robust.

More generally, zeroing the faint fluxes penalises models that predict appreciable flux in those bands. On the other hand, omitting the bands can move $P_z$ in either direction, depending on which solutions the measured fluxes support. For these objects the models that predict flux in the faint blue bands are the low-redshift alternatives, so that zero flux never lowers $P_z$ in \cref{tab:nondetections}.

The zero-flux treatment raises $P_z$ for 17 of the 21 objects, and the other four already have $P_z$ close to unity. Five candidates are robust high-$z$ with zero flux, compared with two using measured fluxes. With the faint bands omitted, none is robust high-$z$ and five favour low redshift. With zero flux all eleven candidates have $P_z\ge0.81$, and JADES-GN\_9538, VICIADGO and COSMOS\_84213 join CEERS\_17384 and Capotauro in the robust tier, with $P_a=0.75$, 0.72 and 0.61. Omitting the bands has the opposite effect on the dropouts whose case rests on their blue non-detections, so that CEERS\_17384 falls to $P_z=0.59$ and $P_a=0.09$ and Capotauro to 0.73 and 0.12. For ARCERIO, BUDIARA and VICIADGO, whose faint positive blue fluxes count against the high-redshift solution when they are used as measured, omitting the bands instead raises $P_z$, to 0.52, 0.54 and 0.94.

Three confirmed high-redshift controls stay robust under all treatments. For MoM-z14 the zero-flux test raises $P_z$ from 0.16 to 0.63 and $P_a$ from 0.0023 to 0.0209. Its $P_a$ remains below 0.5 in all cases. With measured fluxes three of the six known interlopers are classified as robust high-$z$, compared with four after zeroing the faint fluxes and two after omitting the bands. Zero flux moves UDS\_56824 into the robust high-$z$ class ($P_z=0.99$, $P_a=0.87$), and omitting the bands makes CEERS\_15937 prior-sensitive ($P_a=0.10$). CEERS-93316 and COSMOS\_35731 remain robust high-$z$ under all three treatments. Their misidentification therefore comes from the templates rather than from the faint bands. For the six interlopers together, zero flux gives $P_z\ge0.72$ for all of them and classifies none as robust low-$z$, against two with measured fluxes or omitted bands.

 The treatments therefore trade the recovery of real galaxies against the rejection of interlopers. Zero flux comes closest to the published probabilities of the candidates and gives MoM-z14 its highest probability, but it classifies none of the interlopers as low-redshift, while omitting the bands is the most cautious choice for the candidates but still keeps the two interlopers whose failure comes from the templates. Changing the treatment of faint fluxes can move an object across the class boundaries, as for BUDIARA, whose $P_z$ rises from 0.09 to 0.93. For the objects with $P_z<1$, where $k$ is defined, it lies between 0.01 and 0.14 and changes between treatments by at most a factor of 4.4. The scale-factor prior always lowers the odds, but the size of this shift, and therefore the class, can depend on the treatment of faint fluxes. The prior shift nevertheless changes less between treatments than the probabilities themselves, since the treatment of faint fluxes changes the likelihood ratio between the competing solutions, whereas the redshift prior multiplies the odds by a factor that stays within 0.01--0.14. The two choices therefore act largely separately, and both should be stated with a classification.

\section{Discussion}
\label{sec:discussion}

The comparison between the two priors separates two questions that the usual selection combines. The first is whether the data prefer the high-redshift interpretation, which is measured by the likelihood and the region evidences. The second is how much weight the prior gives to the high-redshift range, which can bias the final inference. For a prior flat in redshift the second answer depends on an arbitrary upper bound and, for the extreme candidates, on a range of redshift that corresponds to a very short interval of cosmic history. The scale-factor prior can be normalised without an upper bound. Under either prior, the posterior can still depend on the fitted range if the grid truncates a mode, as it does for Capotauro when the upper bound is set at $z=20$. Within a bound that contains the full likelihood, a candidate keeps a high probability under the scale-factor prior only when the data clearly favour its high-redshift solution. This is a statement about posterior odds under the adopted priors and models, rather than about photometry alone.

Our results also show that the competing solution matters as much as the high-redshift one. Since $k$ scales as $(1+z_{\rm low})^2$, a high-redshift solution at $z\simeq31$ loses a factor of $\simeq10$ in odds under the scale-factor prior if its alternative lies at $z\simeq9$, and a factor of $\simeq90$ if the alternative lies at $z\simeq2.5$. The location of the low-redshift solution depends on the SED model, and Capotauro shows that two codes with the same best high-redshift fit can reach different classifications for this reason. The scale-factor probability therefore needs to be reported with the location of the competing solution and, where possible, from more than one SED model.

The physical branch adds a second effect that template fitting does not capture. In GalaPy the region evidences also account for how much of the physical parameter space fits the data, and this Occam factor turns a large likelihood ratio, such as that of Capotauro, into a modest Bayes factor. {The age prior also contributes to this factor. For Capotauro a fixed upper bound on the age changes $\ln B_{\rm h/l}$ by $\simeq-0.6$ relative to the conditional age prior, because fewer ages are allowed at high redshift. With the conditional age prior this extra factor is absent, so that the remaining Occam factor reflects only the physical model.}

\subsection{Bayesian and astrophysical interpretation}
\label{sec:bayesian_interpretation}

{The Bayesian evidence averages the likelihood over the whole prior instead of taking only its best value, so it is lowered when the prior gives much room to parameter values that fit poorly \citep{kass1995bayes,trotta2008bayes}. This is exactly the effect we want to isolate, since we keep the likelihood and the SED model fixed and change only the redshift prior. It is not, however, evidence that flat $a$ is the physical distribution of galaxies. A physical prior would couple redshift to luminosity, spectral type, survey selection and comoving volume, as in magnitude-dependent photometric-redshift priors \citep{benitez2000bpz,brammer2008eazy}. At $z>10$, however, these are the very quantities that JWST surveys aim to measure, so adopting a current luminosity function would make the selection more efficient but would also tie the result to an uncertain model of the galaxy population.}

Population-informed priors already exist, linking redshift to stellar mass and star formation \citep{tanaka2015photoz} or combining redshift, mass and star-formation-history priors for deep JWST photometry \citep{wang2023prospector}, and hierarchical analyses infer the population and the individual redshifts jointly with the selection function \citep{leistedt2016hierarchical,leistedt2023sps}. Our comparison complements them as a test on single objects that can be applied before spectroscopic samples are large enough to pin down the population prior at high redshift.

{The recent CAPERS spectroscopic evaluation makes this distinction especially concrete \citep{donnan2026capers}. Among 183 photometric candidates at $z_{\rm phot}\geq8.5$ with secure spectroscopic redshifts, a UV-luminosity-function prior increased the spectroscopic success rate from about 35\% to about 77\% while retaining greater completeness than conservative signal-to-noise and $\Delta\chi^2$ cuts. This shows the practical value of a calibrated astrophysical prior, but it does not remove the need for our diagnostic, because the luminosity-function result depends on an assumed population model, whereas $[P_a,P_z]$ shows how much the answer depends on the prior before any such model is chosen.}

Bayesian rare-object searches have compared population-informed and uniform priors to rank high-redshift quasars against much more numerous stellar contaminants \citep{mortlock2012quasars}, and JWST galaxy searches often adopt a flat luminosity prior precisely because the bright-end luminosity function is not yet well determined \citep{bradley2023whl}. To our knowledge, however, no previous study has isolated the effect of the redshift coordinate for extreme JWST candidates by comparing priors uniform in $z$ and in $a$ in both a template fit and a physical SED fit with full evidence calculations. Our contribution is therefore not the general point that priors matter, but a simple diagnostic that shows how much weight a standard flat-$z$ analysis gives to the high-redshift region, without any luminosity-function model. When the data are decisive the two priors agree, and when they are not, the change in the ranking flags the candidates whose contribution to the bright-end abundance still depends on the prior.

\subsection{Analysis of spectroscopic controls }
\label{sec:spec_control}

The spectroscopic controls let us separate two questions that can be easily conflated, namely whether our homogeneous analysis reproduces the published photometric redshift and whether it finds the true one. Our EAZY fits reproduce the qualitative published solution for four of the five original controls, place three on the correct side of $z_{\rm th}=10$, and contain the spectroscopic redshift within the formal 68\% interval for only one, JADES-GS-z14-0. CEERS-93316 was originally assigned $z\simeq16.4$ \citep{donnan2023uvlf}, before a dusty low-redshift interpretation was proposed \citep{zavala2023dusty} and spectroscopy established $z=4.912$ \citep{arrabalharo2023confirm}, and our fits reproduce the catastrophic photometric solution rather than the true redshift. Conversely, the published analysis of MoM-z14 supplemented its baseline templates with dedicated strong-line and dusty-interloper spectra \citep{naidu2025mom}, whereas we use the same template library as for the main sample. For GHZ2 and JADES-GS-z13-1-LA the EAZY intervals are too narrow to contain the spectroscopic redshift, which suggests that the quoted intervals depend on the adopted error floor and, for JADES-GS-z13-1-LA, on the medium bands near the break that are missing from our common filter set. These scenarios therefore test the completeness of the templates and the photometric modelling, not the choice between the two priors.

Agreement between codes and between priors is therefore not enough to establish the right redshift when both model families miss the true solution. For CEERS-93316 EAZY and GalaPy agree with each other and with the original photometric claim, and all disagree with the spectroscopy, because neither model family reproduces its photometry at $z\simeq5$ ($\chi^2=57$ in GalaPy against 4.0 at $z\simeq16.7$). In the opposite case, a disagreement between the two priors, as for MoM-z14, shows that the result depends on the model or the prior, but does not tell which solution is correct. MoM-z14 also shows that the scale-factor threshold is a test of prior sensitivity rather than a guarantee of purity or correctness, because a spectroscopically confirmed galaxy remains ambiguous under the adopted SED and noise models.

 Among the six completed GalaPy controls, JADES-GS-z13-1-LA and GHZ2 remain robust, MoM-z14 and the interloper UDS\_56824 fall below the scale-factor threshold, and CEERS-93316 and CEERS\_15937 remain robust false positives. The classification can flag a real but ambiguous galaxy but cannot correct a fit that is confidently wrong because the templates are incomplete. Completing the templates is a question about the astrophysics of these galaxies in its own right, which we do not address here. We take the available template sets and SED models as given and study how the choice of prior, and the treatment of the data in the likelihood, change the inference for a fixed model.

{The wider spectroscopic record puts these failures in context. The large JADES sample finds excellent aggregate photometric-redshift performance while explicitly testing stellar contamination \citep{hainline2024jades}, and bright-end spectroscopy has confirmed galaxies to $z\simeq14$ while also showing that some luminous candidates are passive or dusty systems at $z\simeq3$--5 \citep{harikane2025uvlf}. Our ten controls therefore do not measure the overall rate of catastrophic outliers, and they test instead the cases where missing galaxy, emission-line or stellar templates can produce a confident but wrong posterior.}

The main limitation remains the small and heterogeneous control sample. The six completed GalaPy controls provide an external cross-code check but do not calibrate the probability thresholds adopted for the main sample. Further limitations are the IGM model, which does not include the damping wing of a neutral IGM and therefore allows Lyman-$\alpha$ emission at $z>10$ (we verified that the high-redshift fits do not rely on it), the fixed template set of EAZY, and the single star-formation-history family of GalaPy. Independent studies show that templates optimised for identifying high-redshift galaxies need not be optimal for reconstructing their full SEDs, and that some confirmed objects remain poorly described by every tested template family \citep{larson2023templates,clausen2025templates}. Pre-JWST forecasts also showed that low-redshift contamination depends strongly on the coverage at blue wavelengths, on the detection significance and on the choice of filters \citep{bisigello2016filters}. 

\section{Conclusions}
\label{sec:conclusions}

We have compared priors flat in redshift and flat in the scale factor for the selection of extreme JWST high-redshift candidates, without introducing any astrophysical population prior. Our main conclusions are the following.
\begin{enumerate}
\item With a prior flat in redshift the prior odds of the high-redshift region grow linearly with the upper bound of the redshift grid, whereas with a prior flat in $a$ they converge ($\mathcal{O}_a^{\rm prior}=0.074$ against $\mathcal{O}_z^{\rm prior}=3.0$ for $z_{\rm th}=10$ and $z_{\max}=40$). The posterior depends on the bound only where the likelihood is still non-zero, and Capotauro is the only candidate with appreciable sensitivity to the tested upper bounds, because a bound of $z=20$ truncates its high-redshift mode.
\item The change of prior multiplies the posterior odds by $k\simeq[(1+z_{\rm low})/(1+z_{\rm high})]^2$, with measured values $k\simeq0.01$--$0.18$. It therefore depends on the location of the competing low-redshift solution.
\item Within the declared class $\pi_n(z)\propto(1+z)^{-n}$ for $0\le n\le2$, $P_n(z>z_{\rm th})$ decreases monotonically for any posterior shape. {The interval $[P_a,P_z]$ therefore contains the probability for every prior of the class,} and $P_a\ge p_{\rm cut}$ is equivalent to passing the cut for every prior within the adopted class.
\item With EAZY two of eleven candidates (CEERS\_17384 and Capotauro) keep $P(z>10)\ge0.5$ under the scale-factor prior, and with GalaPy only CEERS\_17384 does ($P=0.97$ and 0.77). All other candidates with high flat-redshift probability are prior-sensitive.
\item Capotauro has the same best-fitting solution at $z\simeq31$ in both codes, but its competing solution lies at $z\simeq9$ in EAZY and at $z\simeq2.5$ in GalaPy, so that its scale-factor probability is 0.80 and 0.045, respectively. The GalaPy result exposes sensitivity to the competing galaxy solution and does not establish Capotauro's physical nature.
\item {In physical SED fitting, rejecting models older than the Universe from an age prior with a fixed upper bound removes more models at high redshift and therefore acts as an additional redshift prior. Letting the upper bound of the age prior follow the age of the Universe at each redshift removes this effect.}
\item For four of the ten spectroscopic controls, $P_z$ and $P_a$ both round to 1.00 in all completed fits, so that where the photometry is decisive the two priors give the same result. The spectroscopic controls also show that agreement across codes and priors is not sufficient for correctness, since both EAZY and GalaPy robustly reproduce the catastrophic $z\simeq16$ solution of CEERS-93316. They recover the correct high-redshift interpretation for JADES-GS-z13-1-LA and GHZ2, while MoM-z14 remains model- and prior-sensitive and JADES-GS-z14-0 has no converged GalaPy verdict. Prior-sensitive candidates should therefore be treated as ambiguous rather than rejected, since spectroscopy can decide what their photometry cannot. Of the six low-redshift interlopers, three remain robust high-redshift solutions in EAZY and the scale-factor prior demotes a fourth, UDS\_56824.
\item The treatment of faint measurements changes the likelihood before the redshift prior is applied. Zeroing the faint fluxes increases the number of robust high-redshift classifications in EAZY for both the candidate sample and the known interlopers. The resulting class depends on the adopted prior and on how the faint fluxes enter the likelihood. {Treated as upper limits, the faint fluxes of the F200W-dropouts give probabilities close to those of the discovery analysis \citep{gandolfi2025dropouts}, so that the two analyses are consistent once the faint fluxes are treated in a similar way.} The factor $k$ stays within 0.01--0.14 under every treatment, so the prior comparison holds for each of them, while the treatment should be stated with the probabilities.
\end{enumerate}
In summary, we recommend reporting the prior-class interval $[P_a,P_z]$ rather than promoting either endpoint to a universal selection rule. The location of the competing solution, the treatment of faint fluxes and the dependence on $z_{\max}$ should be reported alongside, and candidates that cross the probability threshold within the class should remain ambiguous pending stronger data or a better-specified population model. In practice, the diagnostic can be applied as soon as a candidate is selected photometrically, before any spectroscopy, to decide how it should enter a follow-up programme. Candidates that stay above the threshold are stable within the adopted prior class and the adopted SED and noise models, but are not thereby guaranteed to be correct, as CEERS-93316 shows. Prior-sensitive candidates are those for which a spectrum would decide what the present modelled photometry cannot, and the confirmed galaxy MoM-z14 shows that genuine high-redshift galaxies can be found among them.

\begin{acknowledgements}
We thank Lumen Boco and Francesco Gabrielli for useful comments. We acknowledge the teams that produced the public JWST imaging, spectroscopy and photometric catalogues used in this work, in particular the ASTRODEEP-JWST catalogue team, and the CDS/VizieR service through which the catalogue rows were obtained. This research made use of EAZY, GalaPy, nautilus, Astropy, NumPy, SciPy, Matplotlib and GetDist. We thank the authors of the published control samples for making their photometric measurements available in machine-readable or tabulated form. AL has been supported by the Istituto Nazionale di Fisica Nucleare (INFN) via the specific national initiative QGSKY.

\textit{Use of AI tools.} During this work we used the AI assistant Claude (Anthropic, model Claude Opus 5.5) through its desktop application, under the continuous direction and review of the authors. All numerical runs were performed by the authors, and the scientific question, the choice of priors, the interpretation of the results and the final text are the responsibility of the authors, who verified all AI-assisted content.

\end{acknowledgements}

\section*{Data availability}
The photometry used in this work is available from the public catalogues and papers linked in \cref{sec:data}. The derived EAZY likelihood grids, prior definitions, GalaPy posterior samples and convergence diagnostics will be deposited in a public repository. A persistent archive link will be inserted before publication.

\bibliographystyle{aa}
\bibliography{jwst_redshift_priors}

\begin{appendix}
\preto\section{\needspace{4\baselineskip}}%
\renewcommand{\dblfloatpagefraction}{0.92}%

\section{Dependence on the upper redshift bound}
\label{app:zmax}

\begin{figure}
\centering
\includegraphics[width=\columnwidth]{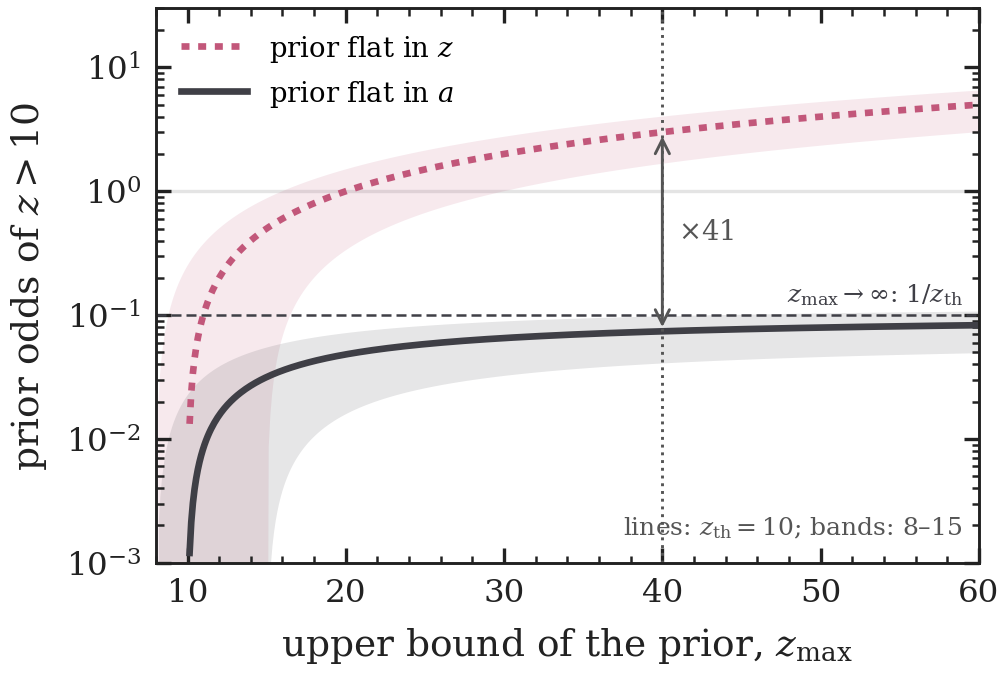}
\caption{Prior odds of $z>z_{\rm th}$ as a function of the upper bound $z_{\max}$ for priors flat in $z$ (rose, dotted) and flat in $a$ (charcoal, solid). Lines are for $z_{\rm th}=10$ and bands span $z_{\rm th}=8$--15. The flat-$z$ odds grow without limit, whereas the flat-$a$ odds converge to $1/z_{\rm th}$, and at the adopted $z_{\max}=40$ the two differ by a factor of 41.}
\label{fig:zmax}
\end{figure}

\Cref{fig:zmax} shows the role of the upper bound $z_{\max}$ in the prior. We repeat the EAZY analysis for $20\le z_{\max}\le50$ by truncating the same likelihood grid. For ten of the eleven candidates $P(z>10)$ changes by less than 0.015 under either prior, because their likelihood vanishes well below $z=20$. Capotauro is the only exception. The choice $z_{\max}=20$ truncates its principal mode near $z\simeq30$, whereas the posterior no longer changes once the upper bound lies beyond the range where the likelihood is non-zero.

\section{SED fits of the example objects}
\label{app:eazy_examples}

\begin{figure*}
\centering
\includegraphics[width=0.86\textwidth]{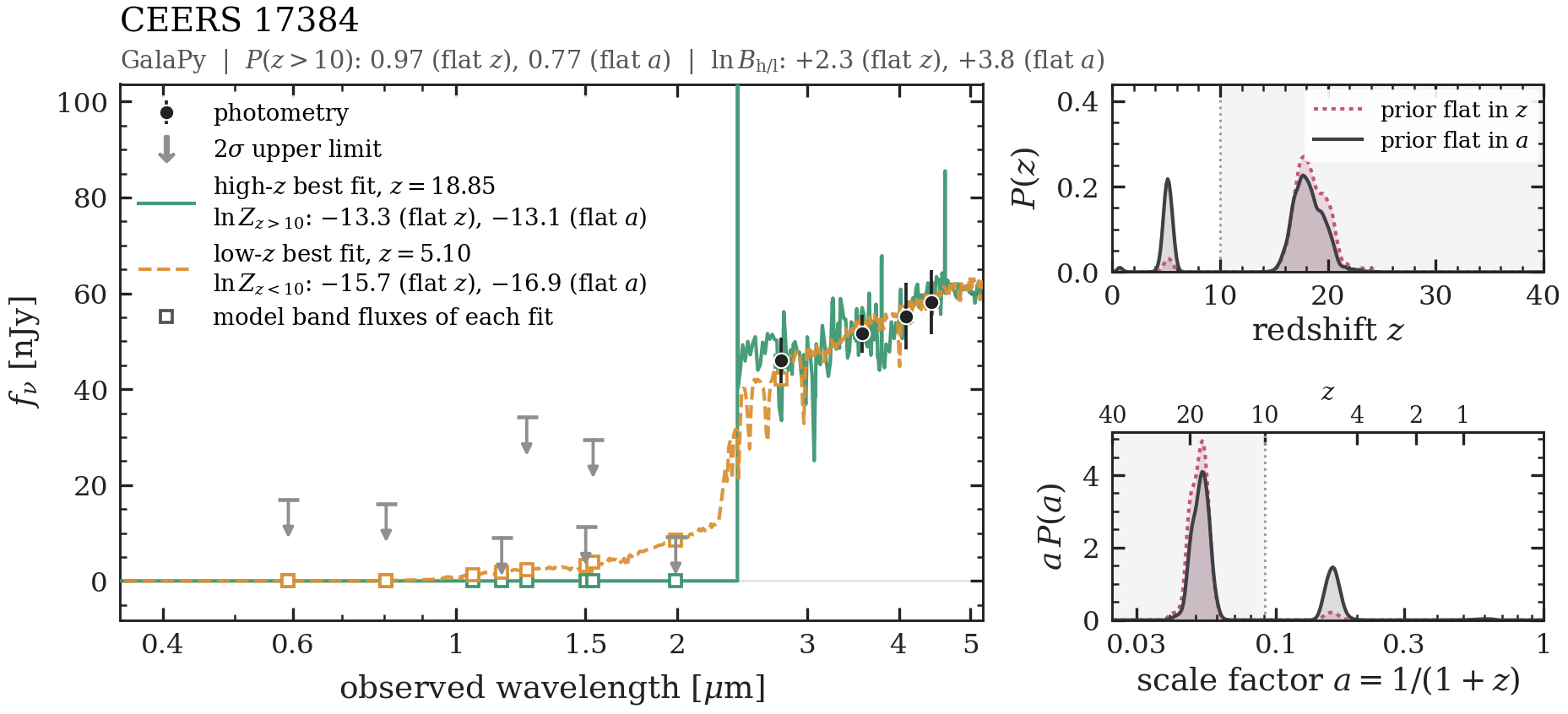}\\[2pt]
\includegraphics[width=0.86\textwidth]{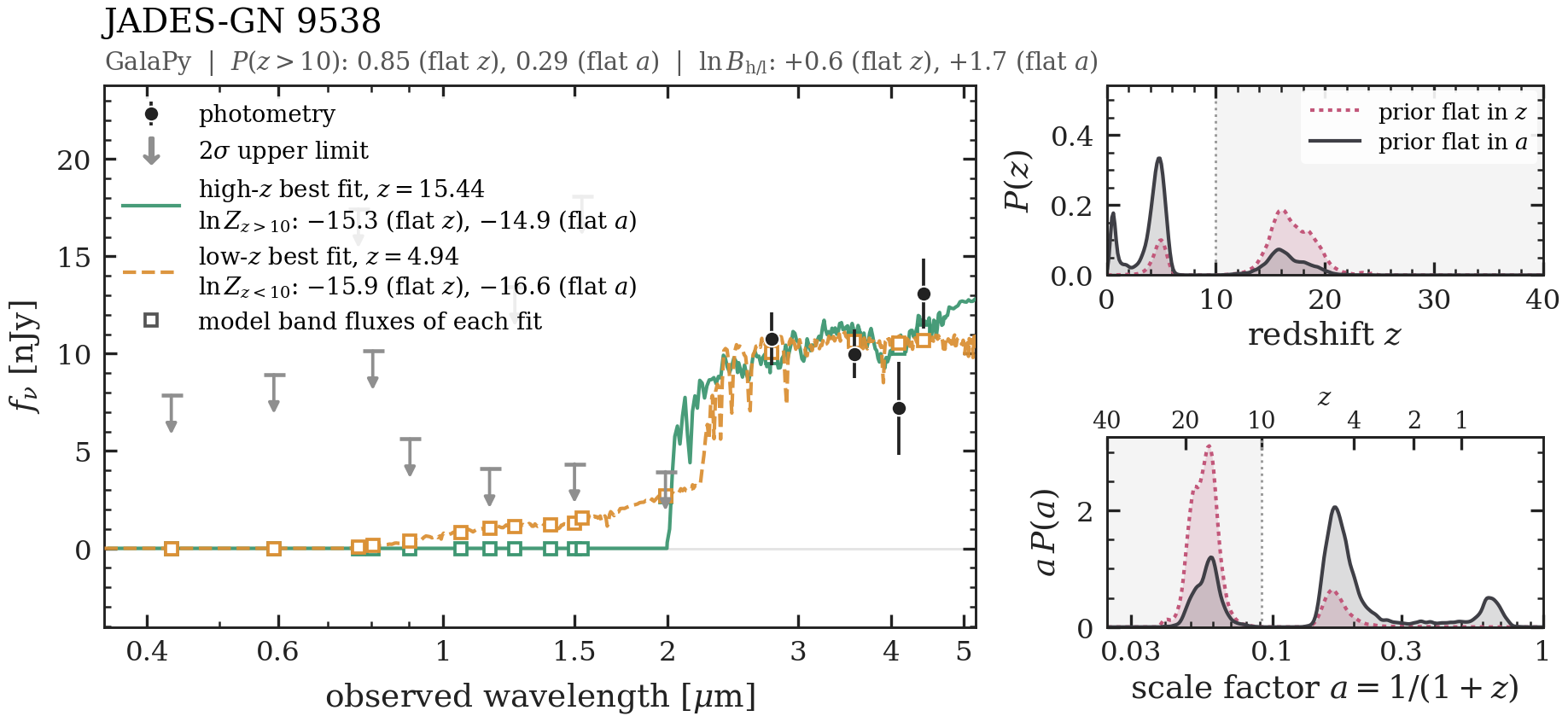}\\[2pt]
\includegraphics[width=0.86\textwidth]{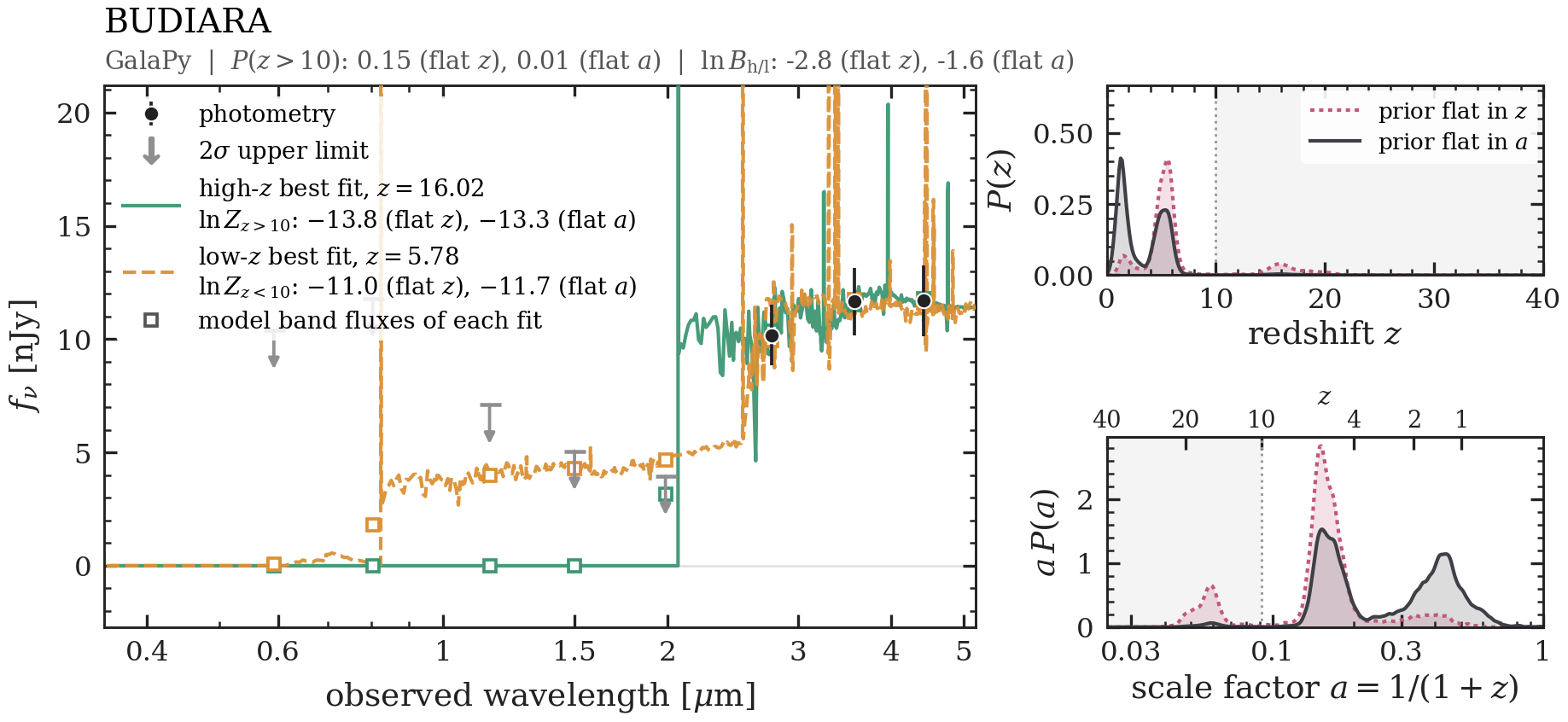}
\caption{GalaPy fits with the conditional age prior for one candidate per class. CEERS\_17384 (top) is the only candidate that is robust in both branches, JADES-GN\_9538 (middle) is prior-sensitive and BUDIARA (bottom) favours low redshift. The left panels show photometry with $2\sigma$ limits and the best fits above (green, solid) and below (orange, dashed) $z=10$, with their model band fluxes and the region evidences under both priors. The right panels show $P(z)$ and $a\,P(a)$ from the runs sampled in $z$ (rose, dotted) and in $a$ (charcoal, solid), combined over the two regions.}
\label{fig:galapy_examples}
\end{figure*}

\begin{figure*}
\centering
\includegraphics[width=0.86\textwidth]{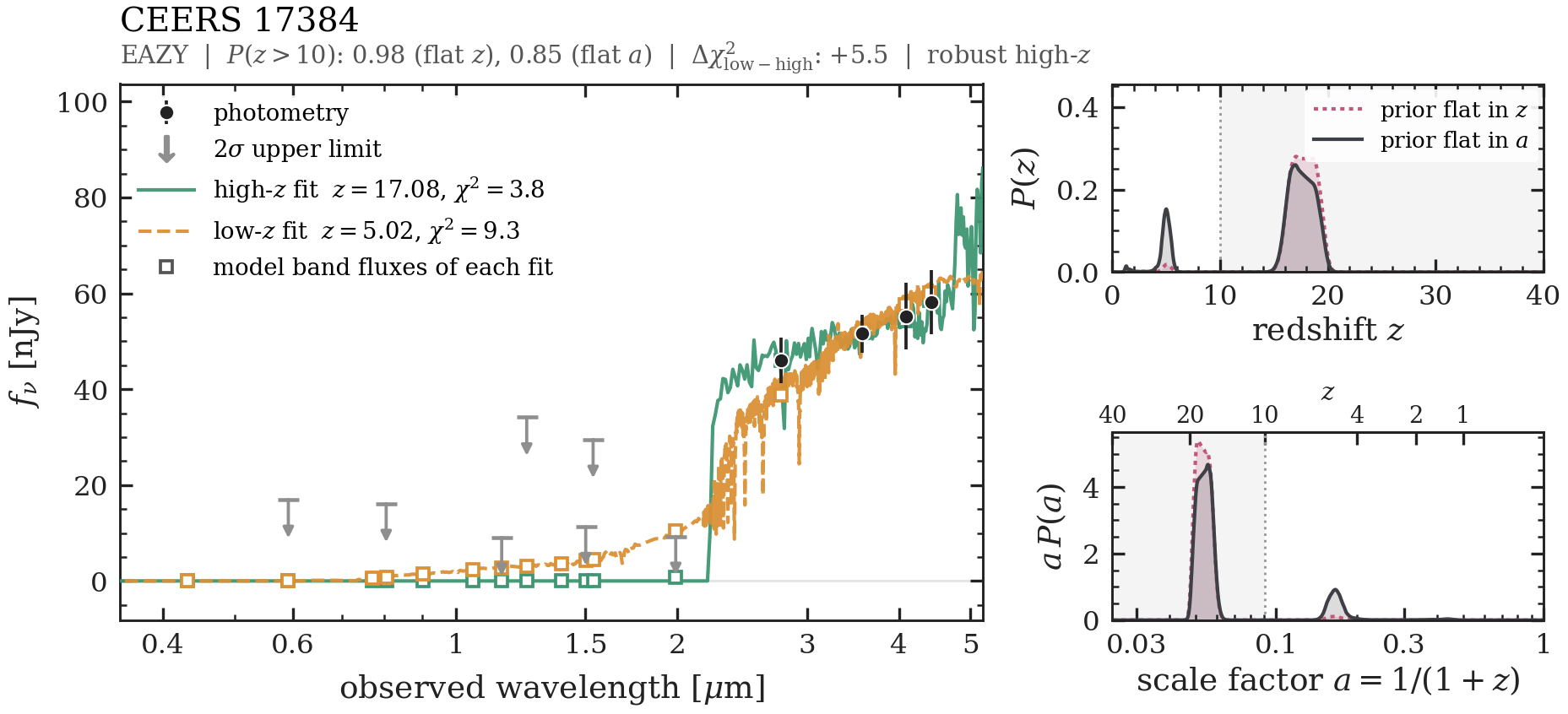}\\[2pt]
\includegraphics[width=0.86\textwidth]{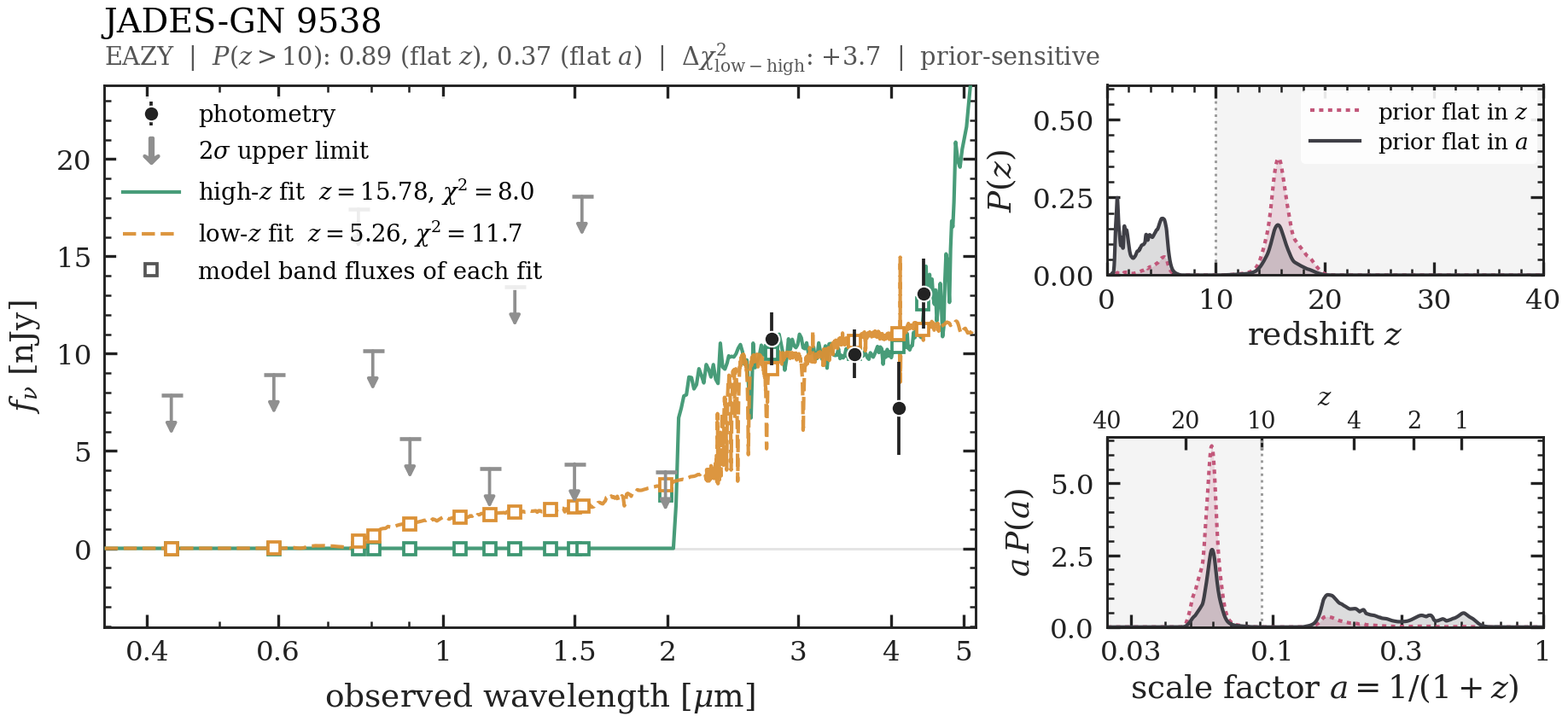}\\[2pt]
\includegraphics[width=0.86\textwidth]{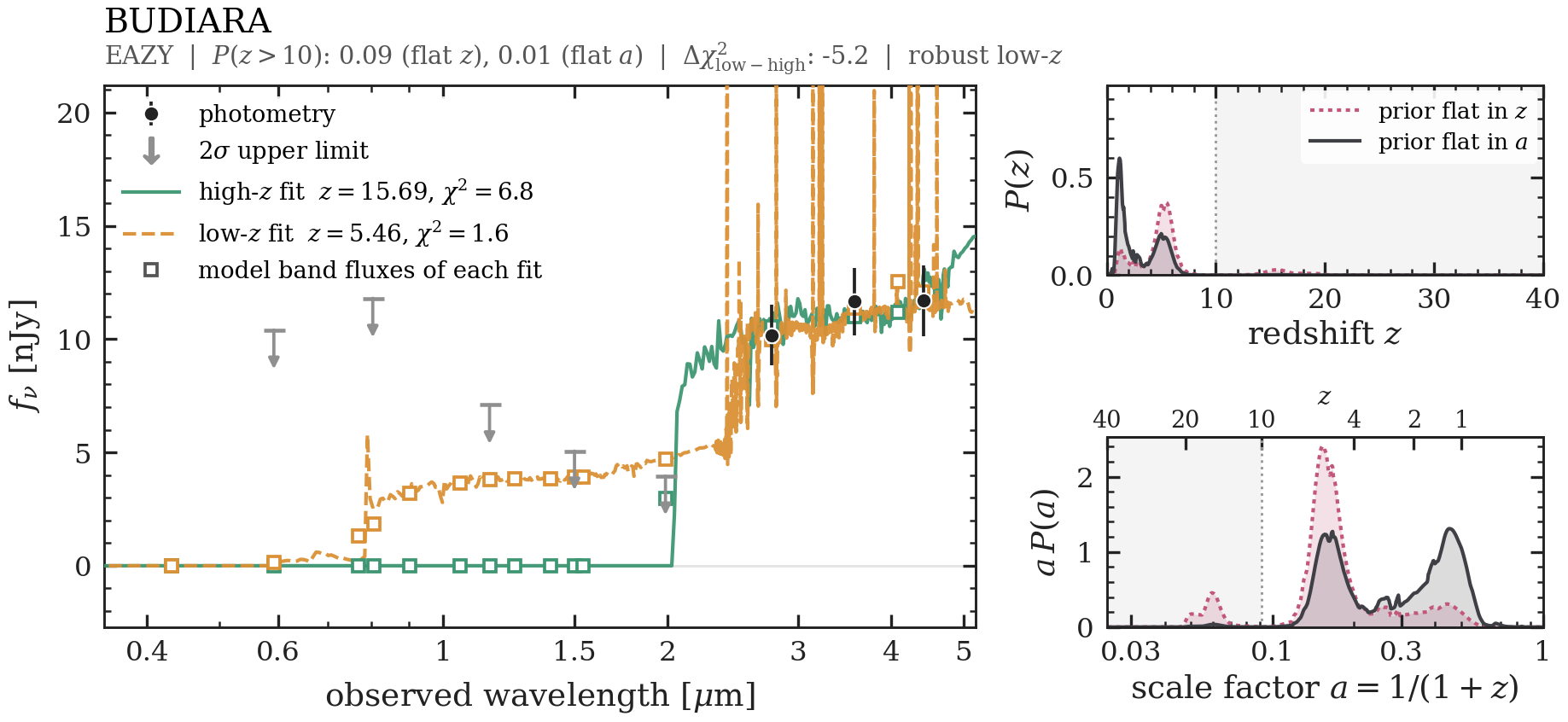}
\caption{Same as \cref{fig:galapy_examples}, for the EAZY fits of the same three objects. The left panels show the best template combinations above and below $z=10$ with their $\chi^2$. The right panels show $P(z)$ and $a\,P(a)$ under the priors flat in $z$ (rose, dotted) and flat in $a$ (charcoal, solid), the latter obtained from the former by the exact change of prior on the redshift grid.}
\label{fig:eazy_examples}
\end{figure*}

\Cref{fig:galapy_examples} shows the GalaPy fits of one candidate per class, discussed in \cref{sec:res_galapy}, and \Cref{fig:eazy_examples} shows the EAZY fits of the same three objects. The high- and low-redshift solutions of the two branches lie at similar redshifts, $z\simeq15$--$18$ and $z\simeq5$--$6$, and EAZY finds the same ranking of the two solutions for each object. 

\section{Treatment of faint fluxes}
\label{app:discovery}

For the three F200W-dropouts that differ most from \citet{gandolfi2025dropouts}, setting the bands below 2.1\,$\mu$m with $|S/N|<2$ to zero flux while keeping their uncertainties gives $P(z>15)=0.91$, 0.97 and 0.76 for BUDIARA, VICIADGO and ARCERIO, close to the published $>0.99$, $>0.99$ and 0.78--0.95, whereas measured fluxes give 0.07, 0.68 and 0.25 and omitting these bands gives 0.31, 0.60 and 0.30. All three use the FSPS templates, the 1\% error floor and the redshift grid of \cref{sec:eazy}. The comparison tests sensitivity to the treatment of faint blue fluxes. The published EAZY configuration leaves their treatment unspecified, so the agreement in probability does not identify which treatment has been implemented therein. Repeating the measured-flux fit {with five further template sets, those of the discovery paper or close substitutes, changes $P(z>15)$ by less than 0.1, and a 5\% error floor changes it by about 0.01 or less.}

The prior comparison behaves in the same way under each convention. The factor $k$ by which the scale-factor prior changes the odds stays between 0.04 and 0.07, since it depends mainly on the location of the two solutions, while the classes follow the change in $P_z$. Under the zero-flux convention BUDIARA and ARCERIO become prior-sensitive, and VICIADGO stays above the threshold for every prior within the adopted class.

\Cref{tab:nondetections} extends this test to all candidates and to ten spectroscopic controls, which include the five F200W-dropouts that CAPERS spectroscopy placed at $z=2.3$--6.6 \citep[their Table~B.1]{castellano2025extreme}, using the faint-flux treatments of \cref{sec:likelihood}. We discuss these results in \cref{sec:res_likelihood}.

\begin{table*}
\caption{EAZY probabilities under three treatments of faint fluxes, for all candidates and controls.}
\label{tab:nondetections}
\centering
\small
\setlength{\tabcolsep}{3.5pt}
\begin{tabular}{l c c c c c c c c c c c}
\hline\hline
 & & & \multicolumn{3}{c}{Measured} & \multicolumn{3}{c}{Zero flux} & \multicolumn{3}{c}{Omitted} \\
Object & $z_{\rm spec}$ & $N_{\rm faint}$ & $P_z$ & $P_a$ & Cl. & $P_z$ & $P_a$ & Cl. & $P_z$ & $P_a$ & Cl. \\
\hline
\multicolumn{12}{l}{Candidates} \\
CEERS\_17384 &  & 8 & 0.98 & 0.85 & R & 1.00 & 0.96 & R & 0.59 & 0.09 & S \\
Capotauro &  & 12 & 0.97 & 0.80 & R & 0.99 & 0.94 & R & 0.73 & 0.12 & S \\
JADES-GN\_9538 &  & 12 & 0.89 & 0.37 & S & 0.98 & 0.75 & R & 0.71 & 0.09 & S \\
COSMOS\_107923 &  & 10 & 0.77 & 0.19 & S & 0.87 & 0.32 & S & 0.38 & 0.05 & L \\
VICIADGO &  & 8 & 0.72 & 0.11 & S & 0.98 & 0.72 & R & 0.94 & 0.36 & S \\
LIZZAN &  & 11 & 0.72 & 0.06 & S & 0.96 & 0.39 & S & 0.30 & $<$0.01 & L \\
COSMOS\_84213 &  & 8 & 0.55 & 0.05 & S & 0.96 & 0.61 & R & 0.23 & 0.01 & L \\
ARCERIO &  & 7 & 0.39 & 0.03 & L & 0.81 & 0.19 & S & 0.52 & 0.05 & S \\
NASPE &  & 9 & 0.52 & 0.03 & S & 0.94 & 0.28 & S & 0.36 & 0.01 & L \\
BUDIARA &  & 5 & 0.09 & 0.01 & L & 0.93 & 0.45 & S & 0.54 & 0.06 & S \\
COSMOS\_118438 &  & 8 & 0.05 & $<$0.01 & L & 0.86 & 0.22 & S & 0.30 & 0.01 & L \\
\hline
\multicolumn{12}{l}{Spectroscopic controls} \\
MoM-z14 & 14.44 & 8 & 0.16 & $<$0.01 & L & 0.63 & 0.02 & S & 0.08 & $<$0.01 & L \\
JADES-GS-z14-0 & 14.18 & 0 & 1.00 & 1.00 & R & 1.00 & 1.00 & R & 1.00 & 1.00 & R \\
JADES-GS-z13-1-LA & 13.01 & 7 & 1.00 & 1.00 & R & 1.00 & 1.00 & R & 1.00 & 1.00 & R \\
GHZ2\_GLASS-z12 & 12.34 & 2 & 1.00 & 1.00 & R & 1.00 & 1.00 & R & 1.00 & 1.00 & R \\
UDS\_56824 & 6.56 & 10 & 0.74 & 0.13 & S & 0.99 & 0.87 & R & 0.74 & 0.11 & S \\
COSMOS\_76919 & 5.18 & 10 & 0.36 & 0.01 & L & 0.91 & 0.20 & S & 0.21 & $<$0.01 & L \\
CEERS-93316 & 4.91 & 2 & 1.00 & 1.00 & R & 1.00 & 1.00 & R & 1.00 & 1.00 & R \\
CEERS\_15937 & 4.91 & 7 & 0.98 & 0.82 & R & 0.99 & 0.88 & R & 0.62 & 0.10 & S \\
COSMOS\_35731 & 3.66 & 9 & 1.00 & 0.97 & R & 1.00 & 1.00 & R & 1.00 & 0.98 & R \\
COSMOS\_31168 & 2.29 & 10 & 0.36 & 0.01 & L & 0.72 & 0.03 & S & 0.13 & 0.01 & L \\
\hline
\end{tabular}
\tablefoot{ $N_{\rm faint}$ counts the bands with $|S/N|<2$. The measured treatment keeps the catalogue fluxes and errors. The zero-flux treatment sets the fluxes of these bands to zero and keeps their errors. Omitted removes them from the fit. All fits use the FSPS templates, the 1\% error floor, $z_{\rm th}=10$ and $z_{\max}=40$. Classes are R (robust high-$z$, $P_a\ge0.5$), S (prior-sensitive, $P_z\ge0.5>P_a$) and L (robust low-$z$, $P_z<0.5$).}
\end{table*}

\section{Detailed results}
\label{app:tables}

 \Cref{tab:eazy_master,tab:galapy_master} give the full EAZY and GalaPy results for the eleven candidates, which \cref{tab:eazy_vs_galapy} summarises in the main text, while \cref{tab:spec_control} shows the results for the ten spectroscopic controls.

\begin{table*}
\caption{EAZY results under priors flat in $z$ and flat in $a$ ($z_{\rm th}=10$, $z_{\max}=40$).}
\label{tab:eazy_master}
\centering
\small
\setlength{\tabcolsep}{4pt}
\renewcommand{\arraystretch}{1.1}
\begin{tabular}{l l c c c c c c c l}
\hline\hline
Object & Ref. & $z_{\rm lit}$ & $z_{\rm high}$ ($\chi^2$) & $z_{\rm low}$ ($\chi^2$) & $\Delta\chi^2$ & $P_z$ & $P_a$ & $k$ & Class \\
\hline
CEERS\_17384$^\ast$ & \citet{castellano2025extreme} & 17.2 & $17.8^{+1.2}_{-1.2}$ (3.8) & $5.1^{+0.4}_{-0.4}$ (9.3) & +5.5 & 0.98 & 0.85 & 0.099 & robust high-$z$ \\
Capotauro$^\ast$ & \citet{gandolfi2025capotauro} & 31.7 & $30.4^{+1.2}_{-1.5}$ (4.5) & $8.9^{+0.5}_{-0.6}$ (9.3) & +4.8 & 0.97 & 0.80 & 0.141 & robust high-$z$$^\dagger$ \\
JADES-GN\_9538 & \citet{castellano2025extreme} & 16.1 & $15.9^{+1.4}_{-0.9}$ (8.0) & $4.7^{+0.7}_{-1.5}$ (11.7) & +3.7 & 0.89 & 0.37 & 0.075 & prior-sens. \\
COSMOS\_107923 & \citet{castellano2025extreme} & 16.3 & $16.2^{+2.5}_{-1.5}$ (8.6) & $4.4^{+0.7}_{-1.2}$ (9.7) & +1.1 & 0.77 & 0.19 & 0.073 & prior-sens. \\
VICIADGO & \citet{gandolfi2025dropouts} & -- & $16.9^{+1.7}_{-1.2}$ (30.5) & $4.8^{+0.6}_{-2.3}$ (31.0) & +0.5 & 0.72 & 0.11 & 0.050 & prior-sens. \\
COSMOS\_84213 & \citet{castellano2025extreme} & 15.6 & $15.5^{+1.5}_{-1.4}$ (29.5) & $4.1^{+1.4}_{-1.4}$ (28.3) & -1.2 & 0.55 & 0.05 & 0.044 & prior-sens. \\
ARCERIO & \citet{gandolfi2025dropouts} & -- & $15.6^{+2.9}_{-2.0}$ (3.3) & $4.2^{+1.6}_{-2.3}$ (2.1) & -1.1 & 0.39 & 0.03 & 0.055 & robust low-$z$ \\
NASPE & \citet{gandolfi2025dropouts} & -- & $16.3^{+2.1}_{-1.3}$ (13.8) & $3.8^{+1.6}_{-2.9}$ (11.6) & -2.1 & 0.52 & 0.03 & 0.025 & prior-sens. \\
BUDIARA & \citet{gandolfi2025dropouts} & -- & $15.9^{+2.3}_{-1.3}$ (6.8) & $5.0^{+0.9}_{-2.5}$ (1.6) & -5.2 & 0.09 & 0.01 & 0.069 & robust low-$z$ \\
COSMOS\_118438 & \citet{castellano2025extreme} & 17.1 & $17.4^{+1.7}_{-1.7}$ (16.2) & $5.0^{+0.3}_{-1.8}$ (6.7) & -9.6 & 0.05 & $<$0.01 & 0.060 & robust low-$z$ \\
LIZZAN & \citet{gandolfi2025dropouts} & -- & $16.9^{+2.2}_{-1.4}$ (23.4) & $3.8^{+1.2}_{-2.9}$ (22.3) & -1.1 & 0.72 & 0.06 & 0.025 & prior-sens. \\

\hline
\end{tabular}
\tablefoot{$z_{\rm high}$ and $z_{\rm low}$ give the posterior median and 68\% interval above and below $z_{\rm th}$ under the prior flat in $z$, with the $\chi^2$ of the best fit in each region in parentheses. We define $\Delta\chi^2=\chi^2_{\rm low}-\chi^2_{\rm high}$. $P_z$ and $P_a$ give $P(z>z_{\rm th})$ for priors flat in $z$ and in $a$. The odds ratio is $k=\mathcal{O}_a/\mathcal{O}_z$. $^\ast$ marks the operational reference cut ($P_z\geq0.7$, $\Delta\chi^2\geq4$). $^\dagger$ marks a dependence of $P(z>z_{\rm th})$ on $z_{\max}$.}
\end{table*}

\begin{table*}
\caption{GalaPy results under priors flat in $z$ and flat in $a$ ($z_{\rm th}=10$, $z_{\max}=40$, conditional age prior).}
\label{tab:galapy_master}
\centering
\small
\setlength{\tabcolsep}{4pt}
\renewcommand{\arraystretch}{1.1}
\begin{tabular}{l c c c c c c c c l}
\hline\hline
Object & $z_{\rm high}$ ($\chi^2$) & $z_{\rm low}$ ($\chi^2$) & $\Delta\chi^2$ & $\ln B_{{\rm h/l},z}$ & $\ln B_{{\rm h/l},a}$ & $P_z$ & $P_a$ & $k$ & Class \\
\hline
CEERS\_17384 & $18.4^{+1.7}_{-1.3}$ (3.9) & $5.2^{+0.4}_{-0.3}$ (6.1) & +2.3 & +2.31 & +3.81 & 0.97 & 0.77 & 0.109 & robust high-$z$ \\
Capotauro$^\ast$ & $31.9^{+0.8}_{-0.8}$ (4.5) & $2.5^{+1.0}_{-0.7}$ (11.1) & +6.6 & +0.29 & -0.45 & 0.80 & 0.04 & 0.012 & prior-sens. \\
JADES-GN\_9538 & $16.8^{+2.2}_{-1.7}$ (9.5) & $4.9^{+0.5}_{-0.7}$ (10.0) & +0.5 & +0.60 & +1.70 & 0.85 & 0.29 & 0.074 & prior-sens. \\
COSMOS\_107923 & $17.2^{+1.9}_{-2.2}$ (6.3) & $4.8^{+0.7}_{-0.6}$ (9.3) & +2.9 & +0.31 & +2.31 & 0.80 & 0.42 & 0.179 & prior-sens. \\
VICIADGO & $17.8^{+1.7}_{-1.4}$ (29.4) & $5.1^{+0.5}_{-0.5}$ (29.6) & +0.2 & +0.66 & +1.82 & 0.85 & 0.31 & 0.078 & prior-sens. \\
COSMOS\_84213 & $16.8^{+2.7}_{-1.9}$ (29.7) & $4.8^{+1.0}_{-0.8}$ (25.9) & -3.9 & -0.93 & +0.44 & 0.54 & 0.10 & 0.096 & prior-sens. \\
ARCERIO & $16.5^{+3.2}_{-1.8}$ (3.1) & $4.8^{+1.2}_{-1.7}$ (1.9) & -1.2 & -0.80 & +0.18 & 0.57 & 0.08 & 0.065 & prior-sens. \\
NASPE & $16.8^{+2.3}_{-1.3}$ (10.6) & $5.1^{+0.8}_{-1.1}$ (10.9) & +0.2 & -0.28 & +0.06 & 0.69 & 0.07 & 0.034 & prior-sens. \\
BUDIARA & $16.3^{+2.6}_{-1.5}$ (6.3) & $5.3^{+0.7}_{-1.1}$ (1.4) & -4.9 & -2.80 & -1.60 & 0.15 & 0.01 & 0.082 & robust low-$z$ \\
COSMOS\_118438 & $17.8^{+2.0}_{-1.3}$ (13.0) & $5.1^{+0.6}_{-0.8}$ (5.8) & -7.2 & -2.05 & -0.97 & 0.28 & 0.03 & 0.072 & robust low-$z$ \\
LIZZAN & \multicolumn{9}{c}{---} \\
\hline
\end{tabular}
\tablefoot{$z_{\rm high}$ and $z_{\rm low}$ give the posterior median and 68\% interval above and below $z_{\rm th}$ under the prior flat in $z$, with the $\chi^2$ of the best fit in each region in parentheses. We define $\Delta\chi^2=\chi^2_{\rm low}-\chi^2_{\rm high}$. $\ln B_{\rm h/l}$ is the region-averaged Bayes factor. $P_z$ and $P_a$ give $P(z>z_{\rm th})$ for priors flat in $z$ and in $a$. The odds ratio is $k=\mathcal{O}_a/\mathcal{O}_z$. $^\ast$ marks the operational reference cut ($P_z\geq0.7$, $\Delta\chi^2\geq4$). The sampling errors are $\sigma(\ln B_{\rm h/l})\le0.02$ and $\sigma(P)\le0.004$ for every object (Sect.~\ref{sec:regions}). For LIZZAN the low-redshift run did not converge (Sect.~\ref{sec:res_galapy}).}
\end{table*}

\begin{table*}
\caption{Spectroscopic control sample with photometry-only results under priors flat in $z$ and flat in $a$ ($z_{\rm th}=10$, $z_{\max}=40$).}
\label{tab:spec_control}
\centering
\small
\setlength{\tabcolsep}{2.5pt}
\begin{tabular}{l c c c c c c c c c c c}
\hline\hline
 & & \multicolumn{5}{c}{EAZY} & \multicolumn{5}{c}{GalaPy} \\
Object & $z_{\rm spec}$ & $z_{\rm phot}$ & $\Delta\chi^2$ & $P_z$ & $P_a$ & Class & $z_{\rm phot}$ & $\Delta\chi^2$ & $P_z$ & $P_a$ & Class \\
\hline
MoM-z14 & 14.440 & 0.66 & $-7.3$ & 0.16 & $<$0.01 & L & 14.78 & $-1.8$ & 0.85 & 0.07 & S \\
JADES-GS-z14-0 & 14.179 & 14.14 & $+592.4$ & 1.00 & 1.00 & R & \multicolumn{5}{c}{---} \\
JADES-GS-z13-1-LA & 13.010 & 12.65 & $+154.6$ & 1.00 & 1.00 & R & 14.14 & $+125.2$ & 1.00 & 1.00 & R \\
GHZ2/GLASS-z12 & 12.342 & 11.97 & $+55.4$ & 1.00 & 1.00 & R & 12.27 & $+46.5$ & 1.00 & 1.00 & R \\
UDS\_56824 & 6.560 & 16.47 & $+0.7$ & 0.74 & 0.13 & S & 17.87 & $-0.3$ & 0.80 & 0.18 & S \\
COSMOS\_76919 & 5.182 & 5.83 & $-4.8$ & 0.36 & 0.01 & L & \multicolumn{5}{c}{---} \\
CEERS-93316 & 4.912 & 16.21 & $+145.0$ & 1.00 & 1.00 & R & 16.66 & $+53.1$ & 1.00 & 1.00 & R \\
CEERS\_15937 & 4.910 & 17.60 & $+5.9$ & 0.98 & 0.82 & R & 18.34 & $+2.8$ & 0.97 & 0.75 & R \\
COSMOS\_35731 & 3.657 & 15.68 & $+11.2$ & 1.00 & 0.97 & R & \multicolumn{5}{c}{---} \\
COSMOS\_31168 & 2.294 & 5.81 & $-5.7$ & 0.36 & 0.01 & L & \multicolumn{5}{c}{---} \\
\hline
\end{tabular}
\tablefoot{$z_{\rm spec}$ is used only as an external label. $z_{\rm phot}$ is the EAZY posterior median under the flat-$z$ prior and the GalaPy median of the region favoured under the flat-$z$ prior. $\Delta\chi^2=\chi^2_{\rm low}-\chi^2_{\rm high}$ compares the best solutions below and above $z_{\rm th}$. R is robust high-$z$ ($P_a\geq0.5$), S is prior-sensitive ($P_z\geq0.5>P_a$) and L is robust low-$z$ ($P_z<0.5$). Dashes mark GalaPy fits that did not converge (\cref{sec:spec_control}).}
\end{table*}

\section{Dependence on the metallicity prior}
\label{app:metallicity}

Our baseline prior on the metallicity, $Z_{\rm gxy}$ uniform in $[0,1]$, extends beyond the parsec22.NTL library, whose highest metallicity is $Z=0.02$, and above this value GalaPy uses the $Z=0.02$ populations. Hence 98\% of the prior gives $Z=0.02$ stars, and the baseline fits in effect fix the stellar metallicity. To check this choice, we repeat the region-split fits with $\log_{10}Z_{\rm gxy}$ uniform in $[-4,\log_{10}0.02]$, the range covered by the library, and with the GalaPy default $\log_{10}N_{\rm MC}$ uniform in $[0,5]$. 

We ran the test for the four candidates closest to the class boundaries (COSMOS\_84213, ARCERIO, VICIADGO and JADES-GN\_9538) and for BUDIARA and COSMOS\_118438, which favour low redshift. We leave out COSMOS\_107923, for which one region fit did not converge. The photometry does not constrain the metallicity, and the best fits hardly change. For the four candidates near the boundaries $P_z$ increases by 0.02--0.17 (COSMOS\_84213 from 0.54 to 0.71) and $P_a$ by up to 0.15 (VICIADGO from 0.31 to 0.47). For BUDIARA and COSMOS\_118438 both probabilities decrease by about 0.01. No candidate changes class. The metallicity prior is thus a further and smaller prior dependence, and it leaves the redshift-prior effect unchanged, so we keep the baseline fits in the main text. 

\section{\texorpdfstring{\protect{Fixed versus redshift-dependent upper bound of the age prior}}{Fixed versus redshift-dependent upper bound of the age prior}}
\label{app:age}

We test the effect of the age prior on Capotauro by repeating the four GalaPy runs {with the age prior uniform in $\log_{10}(t_\star/{\rm yr})$ between 6 and the fixed upper bound 10.2, from which GalaPy then rejects the ages above $t_{\rm U}(z)$.} Relative to the conditional prior, the region evidences change by $\Delta\ln\mathcal{Z}_{\rm high}=-0.77$ and $-0.72$ under the flat-$z$ and flat-$a$ priors, and by $\Delta\ln\mathcal{Z}_{\rm low}=-0.19$ and $-0.17$. As a result, $P(z>10)$ drops from 0.80 to 0.69 under the flat-$z$ prior and from 0.045 to 0.026 under the flat-$a$ prior. 

\section{Dependence on the threshold}
\label{app:zth}

 We repeat the EAZY analysis for $z_{\rm th}=8$, 12 and 15 with the classification of \cref{sec:classification}, and for $z_{\rm th}=8$--12 no candidate changes class. CEERS\_17384 is the most stable, with $P_z=0.98$ and $P_a=0.85$ for every threshold. Capotauro has $P_a=0.98$, 0.80, 0.68 and 0.50 for $z_{\rm th}=8$, 10, 12 and 15, and $P_z$ decreases from 1.00 to 0.87, so that it remains robust at $z_{\rm th}=15$ only just. For JADES-GN\_9538 $P_a=0.37$ for $z_{\rm th}=8$--12 and 0.30 at $z_{\rm th}=15$, with $P_z$ decreasing from 0.89 to 0.75. At $z_{\rm th}=15$ the high-redshift modes of several candidates straddle the threshold and their probabilities decrease, so that COSMOS\_84213 ($P_z=0.37$) and NASPE ($P_z=0.44$) move from prior-sensitive to robust low-$z$. 

\section{Interpolation across the power-prior family}
\label{app:nfamily}

\begin{figure*}
\centering
\includegraphics[width=\textwidth]{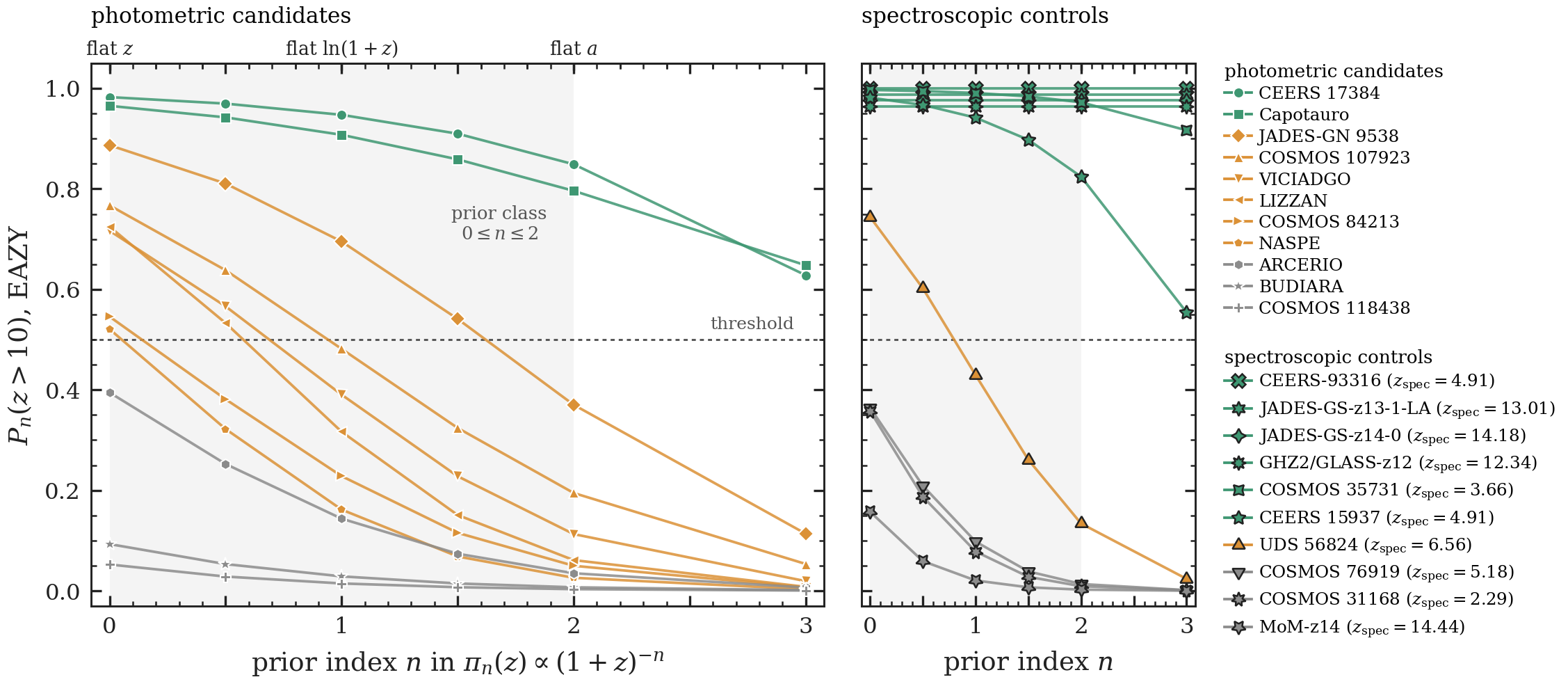}
\caption{We show the EAZY-grid probabilities $P_n(z>10)$ under $\pi_n(z)\propto(1+z)^{-n}$ at $z_{\max}=40$, for the eleven {photometric candidates} (left) and the ten spectroscopic controls (right). Symbols and colours follow \cref{fig:planes}, with the colour giving the EAZY class at $n=2$, and the top axis marks the priors flat in $z$, in $\ln(1+z)$ and in $a$. The shaded range is the adopted prior class $0\le n\le2$, the dashed line is the probability threshold 0.5, and $n=3$ is shown only as an extrapolation beyond the class. The four controls with $P_n=1$ coincide and are offset downwards by 0.012 each for visibility.}
\label{fig:nfamily}
\end{figure*}

\Cref{fig:nfamily} evaluates the prior family directly on the EAZY likelihood grids, and as expected all curves decrease monotonically with $n$ as required by \cref{eq:n_monotonic}. Priors with $n\le1$ are improper on an unbounded redshift interval, so all displayed values use the stated bound $z_{\max}=40$. The four {controls with decisive photometry, including the interloper CEERS-93316,} remain at unit probability throughout the plotted range, while MoM-z14 begins below the threshold. Of the five CAPERS interlopers, CEERS\_15937 and COSMOS\_35731 stay above the threshold throughout the class ($P_a=0.82$ and 0.97), UDS\_56824 crosses it at $n=0.80$, and COSMOS\_31168 and COSMOS\_76919 begin below it. The six prior-sensitive {photometric candidates} cross the threshold within the adopted class, whereas CEERS\_17384 and Capotauro remain above it even at $n=3$. The reweighting uses $n=0$, 0.5, 1, 1.5, 2 and 3 without refitting, and the endpoint values reproduce the stored $P_z$ and $P_a$ to better than $4\times10^{-9}$. The crossing indices are $n = 0.053$ for NASPE, 0.142 for COSMOS\_84213, 0.575 for LIZZAN, 0.692 for VICIADGO, 0.943 for COSMOS\_107923 and 1.621 for JADES-GN\_9538, and the interpolation $k_n\simeq k^{n/2}$ based on the two endpoint odds is accurate to 18\% over $0\le n\le2$.

\end{appendix}

\end{document}